\documentclass[final,5p,times,twocolumn,authoryear]{elsarticle}

\usepackage{amssymb}
\usepackage{amsmath}
\usepackage{comment}
\usepackage{float}
\usepackage{algorithm}
\usepackage[noend]{algpseudocode}
\usepackage{multirow}
\usepackage{stfloats}
\usepackage[hyphens]{url}
\usepackage[hidelinks]{hyperref}
\usepackage{xcolor}

\journal{Smart Energy}

\begin{document}

\begin{frontmatter}

\title{Blockchain-Enabled P2P Energy Trading in Interconnected Microgrids Using Hybrid PSO-DE Optimization}

\author[1]{I.O. Cipleu} 
\ead{cipleu.li.iulia@student.utcluj.ro}  

\author[1]{V.R. Chifu}
\ead{viorica.chifu@cs.utcluj.ro}

\author[1]{C.B. Pop}
\ead{cristina.pop@cs.utcluj.ro}

\author[1]{T. Cioara}
\ead{tudor.cioara@cs.utcluj.ro}

\author[1]{I. Anghel}
\ead{ionut.anghel@cs.utcluj.ro}

\affiliation[1]{organization={Computer Science Department, Technical University of Cluj-Napoca},
            addressline={G. Baritiu}, 
            city={Cluj-Napoca},
            postcode={400027}, 
            state={Cluj},
            country={Romania}}

\begin{abstract}
The increasing penetration of distributed renewable energy sources has intensified the need for flexible and decentralized coordination mechanisms in interconnected microgrids. Peer-to-peer (P2P) energy trading provides a promising solution by enabling local energy exchanges and reducing dependence on the main grid. However, existing approaches often focus on different aspects of P2P energy trading, while the integration of trading optimization, technical feasibility, and transaction execution within the same operational framework remains less explored. To address this challenge, this work proposes a decentralized two level framework for P2P energy trading that combines constraint-aware off-chain optimization with blockchain-based transaction execution. A hybrid Particle Swarm Optimization - Differential Evolution (PSO-DE) algorithm dynamically identifies feasible seller-buyer pairs and determines bilateral energy exchanges while considering network losses, inverter efficiency, storage constraints, battery SoC, and short-term production and demand estimates. The resulting trading decisions are transferred to a Blockchain-Based Coordination Layer (BCL), where smart contracts validate, record, and settle transactions in a decentralized and auditable manner. Simulation experiments involving 50 interconnected microgrids show a $45\%$ reduction in energy imported from the main grid and an average stability level of $90.083\%$, demonstrating the effectiveness of the proposed framework under time-varying operating conditions.

\end{abstract}



\end{frontmatter}

\section{Introduction}
\label{introduction}

The power sector is undergoing a profound transformation driven by decarbonization targets, increasingly stringent climate policies, and the rapid deployment of renewable energy sources. In Europe, this transition has been accelerated by the revised Renewable Energy Directive (RED III), which mandates that, by 2030, at least $42.5\%$ of the European Union's final energy consumption must come from renewable sources \citep{EU2023directive}. Achieving such ambitious targets requires a transition from conventional centralized power systems toward distributed, flexible, and intelligent energy architectures capable of integrating variable renewable generation and coordinating heterogeneous local energy resources.

Despite these advantages, the operation of an individual microgrid remains a complex and dynamic decision-making problem. Local control actions must continuously adapt to variations and uncertainties in renewable generation and demand, changes in battery state-of-charge (SoC), inverter operating constraints, and other local operational limits. Efficiently coordinating generation, consumption, and storage under these time-varying conditions is therefore essential to maintain the reliable and economical operation of each microgrid.

Beyond the internal management of individual microgrids, interconnected microgrids introduce an additional coordination challenge: the exchange of energy among multiple participants. As the number of distributed resources and interconnected microgrids increases, coordination through a single central entity may become increasingly demanding due to communication overhead, computational scalability, information sharing requirements, and decision-making delays. This motivates the development of decentralized and distributed mechanisms capable of coordinating energy exchanges while preserving the operational autonomy of individual microgrids.

In this context, P2P energy trading has emerged as a promising paradigm for enabling direct energy transactions among microgrids. Through P2P trading, microgrids with surplus renewable energy can supply neighboring microgrids experiencing an energy deficit, thereby increasing local renewable energy utilization and reducing reliance on the main grid. Compared with fully centralized trading architectures, P2P mechanisms can support decentralized decision-making, preserve participant autonomy, and improve both the economic and operational performance of interconnected microgrid systems.

Several methodological approaches have been proposed for coordinating microgrid operation and P2P energy trading. These include optimization-based methods, learning and multi-agent approaches, pricing and market-based mechanisms, blockchain-enabled solutions, and game-theoretic models.

{\textbf{Optimization-based methods}} formulate P2P energy trading among interconnected microgrids as an optimization problem in which energy exchanges are coordinated subject to economic objectives and network constraints. For example, \citep{Li2025b} proposed a two-stage P2P energy trading framework for interconnected microgrids, in which Nash bargaining is used to formulate cooperative energy trading, and ADMM provides a distributed solution to determine trading decisions. In a subsequent stage, the resulting energy exchanges are iteratively checked and adjusted to ensure the secure operation of the distribution network. Similarly, \citep{Li2025a} introduced a data-driven co-optimization framework that optimizes P2P trading and network operation under uncertainty while preserving the autonomy of each microgrid. Uncertainty is addressed through distributionally robust optimization (DRO), while an ADMM-based pricing mechanism coordinates transactions. In the same direction, \citep{Wang2023} proposed a two-level distributed optimization framework in which the upper level coordinates network operation, while the lower level optimizes local P2P trading decisions, reducing operating costs while satisfying network constraints. Although these approaches effectively coordinate economic objectives, uncertainty, and network constraints, they rely on explicit mathematical models and iterative coordination, which can increase computational and communication complexity as the number of participants and trading decisions grows.

\textbf{Learning- and multi-agent-based approaches} aim to enable adaptive and decentralized trading decisions in dynamic environments. \citep{Cui2024} proposed a multi-agent deep reinforcement learning framework in which each microgrid learns cost efficient trading policies while preserving transaction consistency. Similarly, \citep{Wu2023} introduced a hierarchical hybrid multi-agent deep reinforcement learning framework for P2P energy trading among multiple heterogeneous microgrids. Their model combines DDQN for flexible demand scheduling and DDPG for energy trading decisions, while an improved mid-market rate pricing scheme coordinates local transactions. In another direction, \citep{Michon2023} developed a decentralized multi-agent P2P trading framework for interconnected microgrids based on a fair price negotiation mechanism between buyers and sellers. While these approaches offer strong adaptivity and support decentralized decision-making, they also introduce additional implementation requirements. Reinforcement learning-based methods typically depend on representative training scenarios and careful policy calibration, whereas multi-agent negotiation may require repeated information exchange among participants. In addition, storage and network constraints must be explicitly embedded in the decision process or enforced through complementary feasibility mechanisms.

\textbf{Pricing and market-based approaches} focus on designing trading structures and pricing rules that improve economic efficiency among participating microgrids. For example, \citep{Steckline2025} proposed a double offer pricing mechanism in which buyers and sellers submit offers that are progressively adjusted to facilitate agreement on the trading price and encourage larger energy exchanges. Similarly, \citep{Ravivarma2024} proposed a hierarchical P2P trading model for community microgrids that combines internal energy pricing with local energy management, reducing operating costs and improving the utilization of renewable energy. In the same direction, \citep{Elimam2025} proposed a transactive energy trading framework for multiple microgrids in a distribution network, incorporating a fair pricing mechanism and a proportional loss sharing strategy. The distributed framework reduced total operating costs while improving fairness among participating microgrids. While these approaches can enhance economic coordination, fairness, and renewable energy utilization, their performance remains strongly influenced by the adopted market rules and pricing structures, which may limit flexibility when microgrids experience rapidly changing generation, demand, and storage conditions.

\textbf{Blockchain-based approaches} aim to improve trust, transparency, and secure transaction settlement in decentralized energy systems through distributed ledgers and smart contracts. For example, \citep{Saeed2024} proposed an Ethereum-based P2P trading framework that automates transactions and demand-response incentives, improving operational efficiency and renewable energy utilization. Similarly, \citep{Huo2025} introduced a blockchain-enabled trading model for interconnected microgrids that combines dynamic pricing, multi-agent coordination, and optimization, achieving lower load-shedding costs and improved reliability. In addition, \citep{Zekiye2024} proposed a blockchain-based framework integrating P2P trading with battery-based energy sharing, reducing wasted energy and reliance on the utility grid. Despite these advantages, blockchain-enabled approaches may introduce additional transaction latency, communication and computational overhead, and scalability challenges, particularly when trading decisions and transaction validation must be performed over short operational time intervals.

\textbf{Game-theoretic approaches} model strategic interactions and benefit allocation among market participants. \citep{Wang2025} proposed a bi-level game framework for P2P energy trading among multiple microgrids, where Nash bargaining determines inter-microgrid trades and coalition mechanisms allocate utility within each microgrid. A distributed ADMM method was used to preserve privacy and scalability. Similarly, \citep{Mitrea2024} introduced a P2P coordination framework for prosumers based on hedonic games, where coalitions are formed according to the social preferences of participants. A genetic algorithm is used to improve the balance between local supply and demand, while blockchain enables decentralized trading. In another direction, \citep{Toderean2023} presented a decentralized coordination framework for self-sufficient energy communities in which prosumers cooperate through blockchain-based smart contracts. Coalition structures are used to balance local generation and consumption, while token mechanisms support fair benefit sharing among participants. However, game-theoretic approaches generally depend on the formulation of participant utilities, preferences, bargaining rules, or coalition criteria, and their coordination complexity may increase when strategic interactions must also consider time-varying storage states, network constraints, and changing operating conditions.

The reviewed literature addresses several important components of P2P energy trading, such as network constraints, pricing, adaptive decision-making, transaction settlement, and strategic interaction. However, these components are not always considered together within the same decision-making process. As a result, trading decisions may not always be based on a complete representation of the actual condition of each microgrid at the moment when the transaction is determined.

This is especially important for storage equipped microgrids, because their ability to buy or sell energy changes continuously with renewable generation, local demand, battery state-of-charge, storage limits, conversion efficiency, and network conditions. These variables determine whether a microgrid can act as a seller, buyer, or neutral participant, which partners can be selected, and how much energy can be exchanged. Therefore, integrating these elements within the same decision process remains an important challenge in P2P energy trading.

To address this gap, this work proposes a two-level coordination framework that connects the internal operation of each microgrid with external P2P energy trading. Local generation, demand, and battery state are first used to determine whether each microgrid acts as a seller, buyer, or neutral participant. A hybrid Particle Swarm Optimization-Differential Evolution (PSO-DE) algorithm then selects feasible seller-buyer pairs and determines the corresponding energy exchange quantities while respecting storage and network constraints. The resulting trading decisions are passed through a Blockchain-Based Coordination Layer (BCL), which provides the logical interface between the off-chain optimization modules and the smart contracts. Smart contracts manage participant registration, transaction verification, settlement, and immutable record keeping. In this way, the proposed framework links operational decision-making with decentralized and auditable transaction execution, while providing a structured approach for coordinating technical feasibility, market participation, and transparent transaction validation and settlement in local P2P energy markets.

The main contributions of this work are summarized as follows:
\begin{itemize}
\item A two-level coordination framework that integrates internal microgrid operation with external P2P energy trading, such that local generation, demand, and battery state directly influence whether each microgrid acts as a seller, buyer, or neutral participant and the resulting energy exchanges.

\item A constraint-aware mathematical formulation of the P2P energy trading problem that models bilateral energy exchanges while accounting for network losses, inverter efficiency, battery state of charge, and storage operating limits.

\item A hybrid PSO-DE optimization algorithm that solves the formulated trading problem by selecting feasible seller-buyer pairs and determining bilateral energy exchange quantities under time-varying operating conditions.

\item A Blockchain-Based Coordination Layer (BCL) that connects the off-chain optimization process with smart contracts for participant registration, transaction verification, settlement, and immutable record keeping, enabling decentralized, transparent, and auditable execution of P2P energy transactions.
\end{itemize}

The remainder of the paper is organized as follows. 
Section~\ref{sec:problem-main} formulates the trading optimization problem and introduces the hybrid PSO–DE algorithm. Section~\ref{sec:blockchain-framework} presents the blockchain-based execution framework. Section~\ref{sec:results} presents the experimental results and evaluates the performance of the proposed algorithm. Section~\ref{sec:conclusion} summarizes the main contributions and outlines future work directions.

\section{P2P Energy Trading}
\label{sec:problem-main}

To enable efficient energy exchange among interconnected microgrids, the trading process is formulated as a constrained optimization problem and solved using a heuristic search algorithm. The proposed hybrid PSO-DE method identifies suitable seller-buyer pairs and determines the corresponding energy exchange quantities while satisfying the imposed operational constraints.

\subsection{Problem Formulation}
\label{sec:problem}
We consider a network of interconnected microgrids modeled as an undirected graph:
\begin{equation}
\label{eq:microgrid-graph}
\mathcal{G} = (\mathcal{M}, \mathcal{E}),
\end{equation}
where $\mathcal{M} = \{MG_i \mid i = 1,\dots,N\}$ represents the set of microgrids and $\mathcal{E}$ is the physical connections between them.

To include interactions with the main electricity grid, an additional node $MG_{N+1}$ is introduced:
\begin{equation}
\label{eq:extended-microgrid-set}
\mathcal{M}' = \mathcal{M} \cup \{MG_{N+1}\}.
\end{equation}

The resulting graph $\mathcal{G}' = (\mathcal{M}', \mathcal{E}')$ captures both P2P exchanges between microgrids and energy imports or exports with the main grid.

An energy transfer between two nodes $MG_i, MG_j \in \mathcal{M'}$ is feasible only if there exists at least one path $P_{ij}$ connecting them in $\mathcal{G'}$:
\begingroup
\begin{equation}
\label{eq:connectivity-condition}
\exists\, P_{ij} \subseteq \mathcal{E}' 
\;\;\Longleftrightarrow\;\;
MG_i \leftrightarrow MG_j.
\end{equation}
\endgroup

At each time step $t$, microgrid $MG_i$ is described by an operational state defined as:
\begingroup
\begin{equation}
\label{eq:mg-state}
MG_i(t)=
\langle
E_{\text{prod}}(t),\,
E_{\text{load}}(t),\,
\hat{E}_{\text{prod}}(t+1),\,
\hat{E}_{\text{load}}(t+1),\,
E_{\text{stored}}(t)
\rangle,
\end{equation}
\endgroup
where $E_{\text{prod}}(t)$ and $E_{\text{load}}(t)$ are current energy production and consumption, respectively. The terms $\hat{E}_{\text{prod}}(t+1)$ and $\hat{E}_{\text{load}}(t+1)$ represent the forecasted production and demand for the next time interval, while $E_{\text{stored}}(t)$ is the energy currently stored in the battery.

The amount of energy stored in the battery directly affects the trading capacity of each microgrid. It is therefore defined at time $t$ as:
\begingroup
\begin{equation}
E_{\text{stored}}(t) = \eta \cdot E_{\text{bat\_cap}} \cdot {SoC}(t),
\end{equation}
\endgroup
where  $\eta \in (0,1]$ is the battery charge-discharge efficiency, $E_{\text{bat\_cap}}$
represents the total storage capacity, and $\mathrm{SoC}(t) \in [0,1]$ indicates the state-of-charge of the battery.

The remaining battery storage capacity at time $t$ is given by:
\begingroup
\begin{equation}
\label{eq:battery-space}
E_{\text{space}}(t)=E_{\text{bat\_cap}}-E_{\text{stored}}(t).
\end{equation}
\endgroup

Based on current production, demand, and battery state, the energy imbalance of the microgrid $MG_i$ at time $t$ is defined as:
\begingroup
\begin{equation}
\label{eq:mg-demand}
D_{MG_i}(t)=
\begin{cases}
E_{\text{prod}}(t)-E_{\text{load}}(t)-E_{\text{space}}(t), \!\!\! & \text{if } E_{\text{prod}}(t)\geq E_{\text{load}}(t), \\[6pt]
E_{\text{load}}(t)-E_{\text{prod}}(t)-E_{\text{stored}}(t), \!\!\! & \text{otherwise.}
\end{cases}
\end{equation}
\endgroup

A positive value of $D_{MG_i}(t)$ indicates an energy deficit, while a negative value indicates surplus energy that can be offered for trading.

To support transaction identification and settlement during the execution phase, each microgrid is assigned a unique external blockchain address. Let $\mathcal{A}=\{a_1,\ldots,a_N\}$ denote the set of all addresses. The correspondence between microgrids and their associated addresses is defined by the following function:
\begingroup
\begin{equation}
\label{eq:ownership_map}
\phi:\mathcal{M}\rightarrow\mathcal{A},
\qquad
\phi(MG_i)=a_i^{(\mathrm{owner})}.
\end{equation}
\endgroup

Using this mapping, the stake associated with microgrid $MG_i$ is defined as:
\begingroup
\begin{equation}
\label{eq:stake_def}
\sigma_i=\mathrm{bal}_{\mathsf{T\!_{ENG}}}\!\left(a_i^{(\mathrm{owner})}\right),
\end{equation}
\endgroup
where $\mathrm{bal}_{\mathsf{T\!_{ENG}}}(\cdot)$ is the token balance of address $a_i^{(\mathrm{owner})}$ in the $\mathsf{T\!_{ENG}}$ ERC-20 asset. This value is used as the stake for validation and decision-making processes within the proposed framework.

To capture the constraints of line capacity, the energy transferred between microgrids $MG_i$ and $MG_j$ is limited by the minimum capacity of the edges along the path connecting them:
\begingroup
\begin{equation}
E_{ij}(t) \le \overline{E}_{ij}
= \min_{e \in \mathrm{P}(i,j)} C(e),
\end{equation}
\endgroup
where $C(e)$ is the capacity of edge $e$, $P(i,j)$ represents a connection path between nodes $i$ and $j$; in the absence of such a path, ${E}_{ij}=0$. 

Each transfer path between microgrids $MG_i$ and $MG_j$ is associated with a score that quantifies its quality, defined as:
\begingroup
\begin{equation}
\label{eq:score-path}
s_{ij} = \frac{1}{W} \sum_{m \in \mathcal{M}_{\text{path}}} w_m \cdot q_m(v_{ij}^{(m)}),
\end{equation}
\endgroup
where $s_{ij}$ denotes the aggregate path score between nodes $i$ and $j$, $\mathcal{M}_{\mathrm{path}}$ is the set of considered electrical metrics (e.g., inverter efficiency, path losses, power factor), $w_m$ are the corresponding weights, and $q_m(\cdot)$ are the normalized metric values after applying penalties. The term $|v_{ij}|=W$ represents the number of inverters located along the path from $i$ to $j$.

The overall energy stability of the interconnected microgrid network is defined as follows:
\begingroup
\begin{equation}
\label{eq:grid-balance}
 \sum_{i=1}^{N} D_{\mathrm{MG}_i}(t) + E_{\mathrm{grid}}(t) \,
\leq \Theta_{\mathrm{stab}},
\end{equation}
\endgroup
where $E_{\text{grid}}(t)$ denotes the energy exchanged with the main grid, and $\Theta_{\mathrm{stab}}$ is the allowable imbalance threshold.

The optimization objective is to minimize energy imports from the main grid while maximizing local balancing and P2P energy exchanges among microgrids:
\begingroup
\begin{equation}
\min \sum_{t=1}^{T} \max(0, E_{\text{grid}}(t)).
\end{equation} \endgroup

\subsection{Hybrid PSO-DE optimization algorithm}

The trading optimization problem involves searching for feasible seller-buyer pairs and determining the corresponding energy exchanges between them. To efficiently explore this solution space, a hybrid PSO-DE algorithm is employed, combining the global search capability of Particle Swarm Optimization with the population diversity introduced by Differential Evolution. The complete optimization procedure is summarized in Algorithm~\ref{alg:pso-optimization}.

In our approach, each candidate solution is represented by an energy transfer matrix $ETM \in \mathbb{R}_{+}^{(N+1)\times(N+1)}$, whose entries define the energy exchanged between pairs of microgrids:
\begin{equation}
\label{eq:matrix_transf}
ETM = \bigl[ ETM_{ij} \bigr]_{i,j=1}^{N+1}, \qquad ETM_{ii}=0,
\end{equation}
where index $N+1$ corresponds to interactions with the main grid, and $ETM_{ij}$ is the energy transferred from microgrid $i$ to microgrid $j$.

The initial population $\{ETM^{pop}\}$ is generated randomly, with values for each cell being bounded by physical capacity limits for transfers. To ensure physically feasible trading decisions, the transfer matrix $ETM$ must satisfy the following constraints:
\begin{itemize}  
    \item  \textbf{No Self-Transfers}: A microgrid cannot transfer energy to itself:
    \noindent 
    \begingroup
\begin{equation}
    \label{eq:transf_rule_1}
    ETM_{ii} = 0, \quad \forall i \in \{1, \ldots, N+1\}.
    \end{equation} \endgroup \noindent

\item \textbf{Role-Based Transfer Restrictions}: At each time step $t$, the trading role of microgrid $MG_i$ is determined by its energy imbalance $D_{MG_i}(t)$. A positive surplus assigns the microgrid as a seller, whereas an energy deficit assigns it as a buyer. If the microgrid is balanced (i.e., $D_{MG_i}(t)=0$), the trading role is selected stochastically according to:
\begingroup
\begin{equation}
\label{eq:random-role}
role(MG_i) =
\begin{cases}
\text{seller}, &
\begin{aligned}
&D_{MG_i}(t) > 0 \lor {}\\
&\quad(D_{MG_i}(t) = 0 \land role^i_{\text{prob}} < 0.5),
\end{aligned}
\\[6pt]
\text{buyer}, &
\begin{aligned}
&D_{MG_i}(t) < 0 \lor {}\\
&\quad(D_{MG_i}(t) = 0 \land role^i_{\text{prob}} \geq 0.5),
\end{aligned}
\end{cases}
\end{equation}
\endgroup
where $role^i_{\text{prob}} \sim \mathcal{U}(0,1)$. The traded energy is limited by sellers' available surplus and buyers' corresponding energy demand. Accordingly, sellers can only export energy, whereas buyers can only import energy, ensuring role consistency within the energy transfer matrix.

{\small
\begin{algorithm}[!t]
\caption{Hybrid PSO-DE with Stagnation Handling}
\label{alg:pso-optimization}
\small
\begin{algorithmic}[1]
\State \textbf{Input:}$MG_k(t)$, for $k \in \overline{1, N}$, parameters configuration
\State Initialize population $\{ETM_t^{pop}\}$ with respect to \Comment{Eqs.~\eqref{eq:transf_rule_1}-\eqref{eq:transf_rule_4_2}}
\State Set $g^{\text{best}} \leftarrow \infty, counter_{stagnation} \leftarrow 0$
\For{$i=1$ to $Iter_{max}$}:
  \For{$j$ in $\{ETM_t^{pop}\}$}: 
  \State Build DE mutation $m_j^i$ \& trial vector $u_j^i$  \Comment{Eqs.~\eqref{eq:de_mutation_short}-\eqref{eq:de_crossover_short}}
    \State Compute noise, jump \& repulsion factors \Comment{Eqs.~\eqref{eq:noise_sampling}-\eqref{eq:particle-neigh}}
  \State Update velocity $v_j^{i+1}$ \& position $ETM_j^{i+1}$\Comment{Eqs.\eqref{eq:pso_position_update}-\eqref{eq:pso_velocity_update}}
  \EndFor
  \For{$e$ in elite}:
    \State Slight perturbation of $e$ \Comment{Eq.\( \)\eqref{eq:perturb_elite}}
    \EndFor
  \If{$counter_{stagnation} > th_{stagnation}$}:
    \State  Apply adaptive mirroring \& projection \Comment{Eqs.~\eqref{eq:mirror}-\eqref{eq:nudge}}
    \State  Boost $F,CR,{factor_{decay}}$, redistribute grid contribution, \\ \(\quad \quad \quad \)replace worst candidates\Comment{Eq.~\eqref{eq:factors}-\eqref{eq:redistrib1}, \eqref{eq:worst}}
  \EndIf
    \State Enforce constraints \Comment{Eqs.~\eqref{eq:transf_rule_1}-\eqref{eq:transf_rule_4_2}} 
    \State Update SoC \& grid terms\Comment{Eqs.\eqref{eq:state_updates_1}-\eqref{eq:state_updates_2}}
  \State Evaluate $fitness(ETM_i)$, $g_{\text{best}}^{local}, ETM_{best}^{local}$\Comment{Eq.~\eqref{eq:fitness_single}}
  \If{$g_{\text{best}}^{local} < g_{\text{best}}$}:
        \State $g_{\text{best}} \leftarrow g_{\text{best}}^{local}$, $ETM_{best} \leftarrow ETM_{best}^{local}$, $counter_{stagnation} \leftarrow 0$
    \Else:
    \State $counter_{stagnation} \leftarrow counter_{stagnation} + 1$
  \EndIf
\EndFor
\State \Return $g_{\text{best}}, ETM_{best}$
\end{algorithmic}
\end{algorithm}
}

 \item \textbf{Trading-Role Constraints}: Energy can be exchanged only between a seller and a buyer. Transactions between two sellers or two buyers are not allowed:
\begin{equation}
\label{eq:transf_rule_4_2}
ETM_{ij} = 0,
\quad \text{if} \quad role(MG_i)=role(MG_j).
\end{equation}
\end{itemize}

Based on the energy transfer matrix $ETM$, the battery SoC of microgrid $MG_i$ is updated according to the energy exchanged with other microgrids:
\begin{equation}
\label{eq:state_updates_1}
SoC_{MG_i}(t+1)
=
SoC_{MG_i}(t)
+
\frac{100\,\eta}{E^{MG_i}_{bat\_cap}}
\sum_{j \ne i}^{N+1}
\left(
ETM_{j i}(t)-ETM_{i j}(t)
\right).
\end{equation}

Energy exchanged with the main grid is represented separately. A positive value indicates that the microgrid imports energy from the main grid, whereas a negative value indicates that it exports energy to the main grid:
\begingroup
\begin{equation}
\label{eq:state_updates_2}
E^{\text{grid}}_{MG_i}(t) = ETM_{(N+1)i}(t) - ETM_{i(N+1)}(t).
\end{equation}
\endgroup
\noindent

The candidate solution is evaluated using a normalized fitness function to ensure smooth bounded scaling:
\begingroup
\begin{equation}
\mathrm{fitness}(ETM)
=
\tanh\!\left(
\frac{\ln(1 + P(ETM)) - w_r \ln(1 + R(ETM))}
{|\bar{P} - \bar{R}| + \varepsilon}
\right),
\label{eq:fitness_single}
\end{equation}
\endgroup
where $P(ETM)$ and $R(ETM)$ are the total penalty and reward terms, $\bar{P}$ and $\bar{R}$ are their moving averages over the last $K$ iterations, $w_r$ controls the reward contribution, and $\varepsilon$ prevents division by zero. Rewards encourage efficient P2P trading, lower grid dependence, stable battery operation, and consistency with predicted generation and demand. Penalties are applied when storage and transfer, SoC, grid use, or demand constraints are violated.

To explore the solution space, each particle $i$ position is iteratively updated according to its current velocity, \({v}_i^{t+1}\):
\begingroup
\begin{equation}
{ETM}_i^{t+1} = {ETM}_i^{t} + {v}_i^{t+1}.
\label{eq:pso_position_update}
\end{equation} 
\endgroup
\noindent

The particle velocity is updated using a hybrid PSO-DE mechanism that balances between global exploration and local exploitation:
\begingroup
\begin{align}
v_i^{\,t+1}
&=
\omega\,v_i^{\,t}
+ c_1\,r_1 \,\big(p_i^{\text{best}} - ETM_i^{\,t}\big)
+ c_2\,r_2 \,\big(g^{\text{best}} - ETM_i^{\,t}\big) \notag\\
&\quad {}+ \alpha_{\text{social}} \,\big(ETM_{r_1}^{\,t} - ETM_{r_2}^{\,t}\big)
+ \beta_{\text{de}} \,\big(u_i^{\,t} - ETM_i^{\,t}\big) \notag \\ &\quad
+ \eta_i^{\,t}  + jump_i^{\,t}
+ rep_i^{\,t},
\label{eq:pso_velocity_update}
\end{align}
\endgroup
where $\omega$ denotes the inertia weight, $c_1$ and $c_2$ are the PSO acceleration coefficients, and $r_1,r_2\sim\mathcal{U}(0,1)$ are random factors. The terms $p_i^{\text{best}}$ and $g^{\text{best}}$ represent the personal and global best positions, while $\alpha_{\text{social}}$ and $\beta_{\text{de}}$ control the contribution of the differential components. The variables $ETM_{r_1}$, $ETM_{r_2}$, and $u_i^t$ generate differential perturbations, whereas $\eta_i^t$, $jump_i^t$, and $rep_i^t$ introduce noise, exploratory jumps, and repulsion to maintain population diversity.

The trial solution $u_i^t$ has its rows generated through binomial crossover:
\begin{equation}
u_{i,j,:}^{t} =
\begin{cases}
m_{i,j,:}^{t},
& \text{if } rand_j < CR
\text{ or } j=j_{rand},\\
ETM_{i,j,:}^{t},
& \text{otherwise},
\end{cases}
\label{eq:de_crossover_short}
\end{equation}
where $j$ denotes a matrix row, ":" denotes all columns in that row,
$CR\in[0,1]$ is the crossover rate, and $m_i^t$ is the mutant
matrix generated through the DE mutation operation:
\begin{equation}
m_i^t =
ETM_{r_1}^t
+ F\left(
ETM_{r_2}^t-ETM_{r_3}^t
\right),
\label{eq:de_mutation_short}
\end{equation}
where $F\in[0,2]$ is the scaling factor, and $r_1$, $r_2$, and $r_3$ are
distinct randomly selected particle indices.

The noise term $\eta_i^t$ promotes exploration and helps prevent population stagnation. It is sampled from a zero-mean Gaussian distribution with an adaptive standard deviation:
\begingroup
\begin{equation}
{\eta}_i^t \sim \mathcal{N}\left(0,\; \mathbf{1}_{[p < \theta_{\text{transf}}]} \cdot {factor_{decay}}(t) \cdot \|{ETM}_i^{t} - \mathbf{g}_{\text{best}}\|\right),
\label{eq:noise_sampling}
\end{equation}
\endgroup
where $\theta_{\text{transf}}$ controls the noise frequency and $\mathrm{factor}_{\mathrm{decay}}(t)$ gradually reduces its amplitude:
\begingroup
\begin{equation}
{factor_{decay}}(t) = \max\left(0.01,\; 0.1 \cdot \left(1 - \sqrt{t / Iter_{max}}\right)\right),
\label{eq:decay_schedule}
\end{equation}
\endgroup
where $t$ is the current iteration and $Iter_{\max}$ is the maximum number of iterations.

The jump term promotes escape from local optima and non-uniform exploration, following a zero-centered Cauchy distribution:
\begingroup
\begin{equation}
\label{eq:jump_cauchy}
{jump}_i^{t} = \gamma \cdot \mathcal{C}(0,1), \quad \text{with small } \gamma.
\end{equation}
\endgroup

The repulsion term prevents particles from clustering and helps maintain
population diversity. It is defined as:
\begin{equation}
rep_i^t =
\lambda_{rep}
\sum_{\ell \in N_i}
\frac{ETM_i^t-ETM_\ell^t}
{\left\|ETM_i^t-ETM_\ell^t\right\|_F+\varepsilon},
\label{eq:repulsion}
\end{equation}
where $\lambda_{rep}$ is the repulsion-strength parameter,
$\varepsilon>0$ prevents division by zero, and
$N_i$ denotes the proximity neighborhood of particle $i$, within the proximity threshold $\theta_{transf}$:
\begin{equation}
\mathcal{N}_i =
\left\{
\ell \neq i :
\left\|ETM_i^t-ETM_\ell^t\right\|_F
< \theta_{transf}
\right\}.
\label{eq:particle-neigh}
\end{equation}

To further avoid stagnation, elite particles are slightly perturbed inside the feasible interval $\left[\underline{E}_{ij},\overline{E}_{ij}\right]$ after each iteration:
\begingroup
\begin{align}
\label{eq:perturb_elite}
& {ETM}_{g^{\text{best}}} = \text{clip}({ETM}_{g^{\text{best}}} + \delta,\; \mathbf{\underline{E}_{ij}}, \mathbf{\overline{E}_{ij}}), \notag \\
&\delta \sim \mathcal{U}(-{factor_{decay}}(t), {factor_{decay}}(t)).
\end{align}
\endgroup

If these perturbations no longer improve fitness (i.e, best fitness value remains unchanged for $th_{stagnation}$ time steps), an adaptive mechanism temporarily increases the evolutionary parameters to help escape local optima:
\begingroup
\begin{align}
\label{eq:factors}
&F = \min(1.0, 1.5 \cdot F), \quad\!\!\!\! 
CR = \min(1.0, 1.5 \cdot CR), \\ \notag
&\alpha_{\text{social}} = \min(1.0, 1.5 \cdot \alpha_{\text{social}}), \quad \!\!\!
\beta_{\text{DE}} = \min(1.0, 1.5 \cdot \beta_{\text{DE}}),\\ \notag
 &{factor_{decay}}(t) = \max(0.01, 2 \cdot {factor_{decay}}(t)).
\end{align}
\endgroup
\indent 
Once stagnation is resolved, the parameters gradually return to their initial values. If microgrid $MG_j$ still relies on the main grid, the corresponding imported energy is redistributed among the other microgrids according to:
\begingroup
\begin{align} 
\label{eq:redistrib} 
& {ETM}_{ij} = {ETM}_{ij} + \frac{{ETM}_{(N+1)j}}{N-1}, i \ne j, \; i,j \in \{1,\dots,N\}.
\end{align}
\endgroup

After redistribution, the main grid contribution is removed from $ETM$, so that the imported energy is reassigned to local microgrid exchanges:
\begingroup
\begin{align} 
\label{eq:redistrib1} 
 {ETM}_{(N+1)j} = 0.
\end{align}
\endgroup

To reduce premature convergence, a selective mirroring operator is applied. For this procedure, a random subset of $ETM$ elements is moved symmetrically around an adaptive reference point $r_{ij}$. The reference point is initially set at the center of the feasible interval $\left[\underline{E}_{ij},\,\overline{E}_{ij}\right]$ and gradually shifted toward the current best solution:
\begingroup
\begin{equation}
\label{eq:mirror}
{ETM}_{ij}^{\text{mirror}} = 
2\,r_{ij} - {ETM}_{ij}, \quad
{ETM}_{ij}^{\text{mirror}} \in 
\left[\,\underline{E}_{ij},\,\overline{E}_{ij}\right].
\end{equation}
\endgroup

After the mirroring step, the elements of the transfer matrix are projected back into the feasible interval $\left[\underline{E}_{ij},\overline{E}_{ij}\right]$ using a bounded projection operator that enforces the limits while keeping the solution slightly inside the admissible interval:
\begingroup
\begin{equation}
\label{eq:nudge}
{ETM}_{ij} = 
\max\!\left(\underline{E}_{ij} + \varepsilon,\;
\min\!\left({ETM}_{ij},\; \overline{E}_{ij} - \varepsilon\right)\right),
\end{equation}
\endgroup
where $\varepsilon=\alpha(\overline{E}{ij}-\underline{E}{ij})$ is a small fraction of the feasible range that prevents the projected values from being exactly on the interval boundaries.

To avoid poor search regions, 20-40\% of the weakest solutions are moved away from the global worst solution $ETM_{\text{worst}}$ according to:
\begingroup
\begin{equation}
\label{eq:worst}
{ETM}_i' = {ETM}_i + \alpha ({ETM}_i - g_{\text{worst}}), \quad \alpha \sim \mathcal{U}(0,1).
\end{equation}
\endgroup

Each solution is then checked against the energy constraints in Eqs.~\ref{eq:transf_rule_1}-\ref{eq:transf_rule_4_2}, and any violations are corrected through small adjustments of the $ETM$ matrix.

\section{Blockchain-Enabled Transaction Execution Framework}
\label{sec:blockchain-framework}

\begin{figure*}[!t]
    \centering
    \includegraphics[width=1\textwidth]{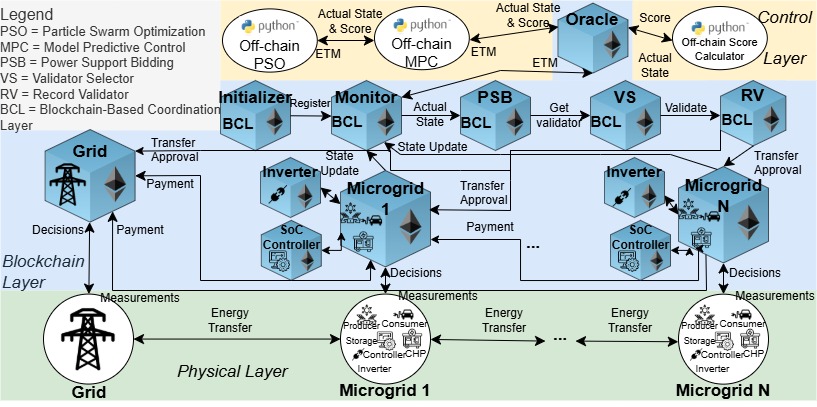}
    \caption{Block Diagram of the Architecture}
    \label{fig:blockDiagramBig}
\end{figure*}

Once the PSO-DE algorithm determines the energy exchanges, the resulting decisions are transferred to the blockchain infrastructure for validation, recording, and settlement. As shown in Fig.~\ref{fig:blockDiagramBig}, the proposed architecture integrates off-chain decision modules with on-chain smart contracts through a Blockchain-Based Coordination Layer (BCL).

\begin{figure*}[!t]
    \centering
    \includegraphics[width=1\linewidth]{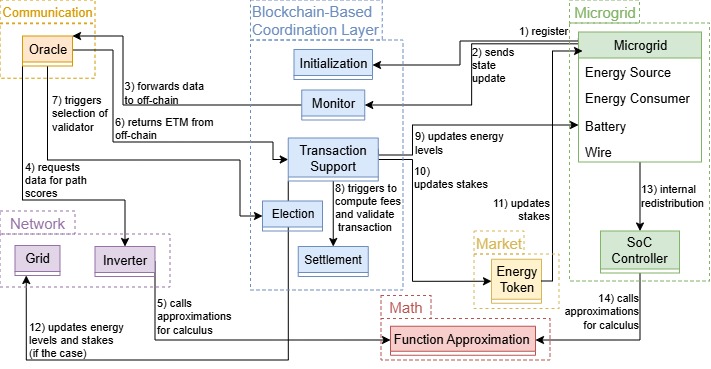}
    \caption{Smart Contract Interactions}
    \label{fig:class_diagram_solidity}
\end{figure*}

The off-chain layer comprises three modules: (i) an MPC module for short-term forecasting, (ii) a path evaluation module for assessing virtual energy transfer paths, and (iii) the PSO-DE optimizer, which generates the Energy Transfer Matrix (ETM). These modules use the current and forecasted state of each microgrid, including generation, demand, battery state of charge, and available transfer capacity.

The resulting ETM is transmitted through the \texttt{Oracle} to the blockchain layer. The BCL provides the logical interface between the off-chain modules and the smart contracts, ensuring consistent exchange of operational and transaction information. On-chain, the smart contracts manage participant registration, transaction verification, settlement, and immutable record keeping. Their structure and interactions are illustrated in Fig.~\ref{fig:class_diagram_solidity}.

The \texttt{Initialization} contract registers each microgrid and assigns a unique identifier for authorization and traceability. The \texttt{Grid} and \texttt{Inverter} contracts store technical parameters such as transfer losses, inverter efficiency, and power factor, which are used to evaluate feasible energy transfer paths. The \texttt{SoCController} updates the battery state of charge to preserve energy balance, while the \texttt{EnergyToken} contract, based on the ERC-20 standard, represents the digital asset associated with traded energy. The \texttt{FunctionApproximations} module supports fixed-point numerical computations in Solidity.

Energy transfer paths are evaluated using Dijkstra's algorithm over the logical network graph. Whenever generation, demand, or battery state changes, the updated microgrid state is reported to the \texttt{Monitor} and forwarded through the \texttt{Oracle} to the MPC module. The MPC estimates the short-term load $\hat{E}{_\mathrm{load}}(t+1)$, which is used to update the demand $D_{\mathrm{MG}_i}(t)$. To avoid unnecessary optimization runs and account for the unpredictability of renewable generation and forecasting errors, a dynamic threshold is defined as:
\begingroup
\begin{equation}
\label{eq:threshold_def}
\theta_t = \max(\theta_{\text{min}}, \theta_{\%} \cdot \hat{E}_{\text{load}}(t{+}1)).
\end{equation}
\endgroup

If $|D_{\mathrm{MG}_i}(t)|<\theta_t$, microgrid $MG_i$ is considered locally balanced and does not participate in P2P trading during the current interval. Microgrids exceeding this threshold are included in the optimization process, which generates the corresponding Energy Transfer Matrix (ETM).

Before execution, the transactions contained in the ETM are validated on-chain. A validator $v_k$ is selected through a Proof-of-Stake mechanism, with a probability proportional to the stake $\sigma_i$ associated with each microgrid owner:
\begingroup
\begin{equation}
\label{eq:pos}
P(v_k = \texttt{MG}_i^{\text{owner}}) = \frac{\sigma_i}{\sum_j \sigma_j},
\end{equation}
\endgroup

The selected validator verifies the proposed transactions, while the \texttt{TransferSupport} contract checks whether each seller has sufficient available energy and each buyer has sufficient receiving capacity. If a transaction cannot be completed through P2P trading, the remaining demand is supplied by the main grid. Valid transactions update the corresponding microgrid energy states and initiate the settlement process.

The \texttt{Settlement} contract determines the token transfer and validator fee as:
\begingroup
\begin{equation}
\label{eq:settlement}
\Delta T = \left\lfloor \frac{a_j}{p^{\mathrm{P2P}}} \right\rfloor, \quad 
T_{\text{fee}} = \kappa_{\text{fee}} \cdot \Delta T,
\end{equation}
\endgroup
where $a_j$ is the confirmed energy transfer and $\kappa_{\text{fee}}$ is the validator reward coefficient. 
The seller receives $\Delta T$ tokens, while the validator receives $T_{\text{fee}}$. The \texttt{EnergyToken} contract updates the corresponding balances and stakes atomically.

The P2P trading price $p^{\mathrm{P2P}}$, constrained by 
$p_{\text{feed-in}} < p^{\mathrm{P2P}} < p_{\text{grid}}$, 
varies over time but remains constant for all transactions within the same time window. It is determined by the local market mechanism and is between the feed-in tariff $p_{\text{feed-in}}$ and the retail grid price $p_{\text{grid}}$.

\section{Evaluation Results }
\label{sec:results}
To evaluate the proposed P2P trading framework, we constructed a hybrid dataset combining real measurements with synthetic network data, designed to reflect the operating conditions of a decentralized energy system. Real data include 15-minute resolution measurements of energy consumption, renewable generation, and battery storage for microgrids with prosumers and local storage systems \citep{Faia2021}, together with inverter characteristics collected from practical studies \citep{prabakar2024fuel}. Synthetic data describes the structure of the electrical network, including line connectivity, transfer limits, and capacity constraints required to simulate energy exchanges between interconnected microgrids.

\subsection{Trading Performance Evaluation}

To assess the practical impact of the proposed framework, two operating scenarios were considered. In the baseline scenario, microgrids operate independently and rely entirely on the centralized grid to cover local deficits. In the P2P scenario, microgrids coordinate their energy flows by exchanging local surpluses and deficits, minimizing the need for support from the main grid.

To quantify the reduction in grid dependence, the indicator $\Delta_{\mathrm{Grid}}$ is defined as:
\begingroup
\begin{equation}
\Delta_{Grid} = 100 \times \left(1 - \frac{E_{imp}^{P2P}}{E_{imp}^{base}}\right),
\end{equation}
\endgroup
where $E_{imp}^{P2P}$ and $E_{imp}^{base}$ are the total energy imported from the main grid in the P2P and baseline scenarios, respectively. A positive value of $\Delta_{\mathrm{Grid}}$ indicates reduced grid dependence and higher local autonomy.

The imported energy is computed as follows:
\begingroup
\begin{equation}
E_{imp}^{P2P} \!=\! \sum_{t=1}^{T} \! \max(0,\, \! Grid(t)_{P2P}), \!\quad\!
E_{imp}^{base} \!=\! \sum_{t=1}^{T} \! \max(0,\, \! Grid(t)_{base}),
\end{equation}
\endgroup
where the instantaneous imported energy is given by:
\begingroup
\begin{equation}
Grid(t) = \sum_{m=1}^{N} [E_{load}^m(t) - E_{prod}^m(t) \pm E_{stored}^m(t)] - \sum_{i \neq j} ETM_{ij}(t),
\end{equation} 
\endgroup
where $N$ is the number of microgrids. The first term represents the aggregated net deficit of the microgrids, while $ETM_{ij}(t)$ is the energy transferred between microgrids through the P2P mechanism. In the baseline scenario, $ETM_{ij}(t)=0$.

\begin{figure}
    \centering
     \includegraphics[width=1\linewidth]{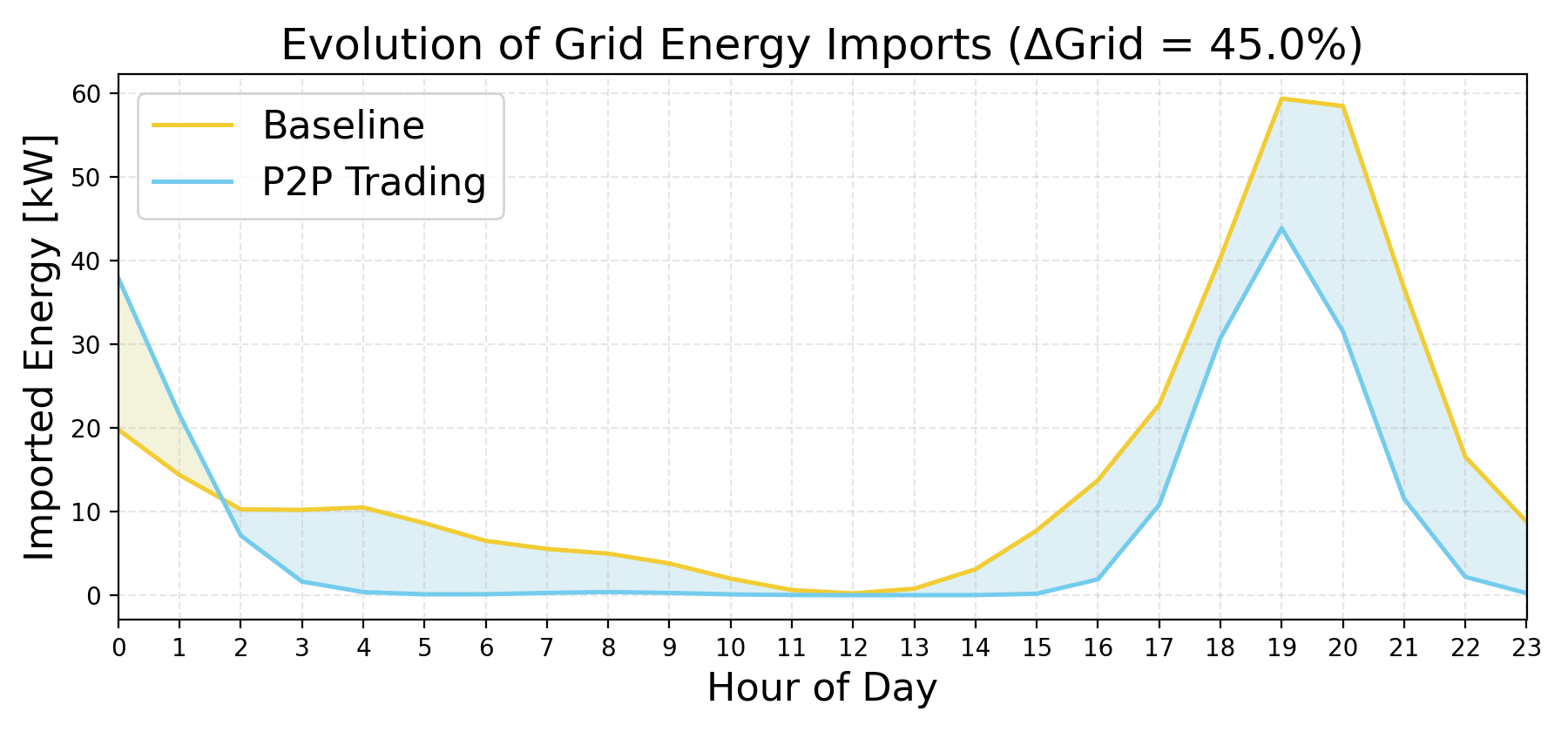}
    \caption{Reduction of Main-Grid Imports Achieved Through P2P Trading}
    \label{fig:compBaseline}
\end{figure}

Fig.~\ref{fig:compBaseline} compares the hourly energy imported from the main grid under the baseline and P2P trading scenarios over a 24-hour period. 
Overall, the proposed trading mechanism reduces dependence on the main grid by 45\% over the analyzed period, representing an aggregate improvement across the entire time horizon. At the beginning of the day, the P2P scenario requires a higher grid import than the baseline. However, between approximately 03:00 and 16:00, grid imports under P2P trading remain close to zero, indicating that local generation and energy exchanges between microgrids are sufficient to cover most of the demand during these intervals.

During the evening peak, both scenarios require energy from the main grid, but the P2P scenario consistently imports less than the baseline. At 19:00, the baseline import is close to $60kW$, compared with approximately $44kW$ under P2P trading. At 20:00, the difference becomes larger, with the baseline remaining close to $58kW$ while the P2P import decreases to approximately $31kW$. A similar reduction is observed at 21:00, when the P2P scenario requires only about $11kW$ compared with approximately $36kW$ in the baseline case.
These variations reflect changes in local energy surplus, battery SoC, demand, and available P2P trading opportunities throughout the day. Overall, the results show that the proposed mechanism substantially reduces grid imports over the complete operating horizon, although the level of the reduction varies across different periods of the day.

To evaluate the operating condition of each microgrid after P2P trading, an energy stability index is defined on a scale from 0 to 100. A higher value indicates that the microgrid operates closer to the desired energy balance and within its battery, grid, and demand constraints. The index considers five conditions that can affect stability: energy imbalance, battery SoC outside the desired operating range, excessive interaction with the main grid, unmet local demand, and surplus energy that cannot be locally used or stored. Each condition is represented by a normalized penalty \(\phi_{i,k}(t)\in[0,1]\). The stability of microgrid \(k\) at time \(t\) is calculated as:
\begingroup
\begin{equation}
\label{eq:stability-def}
\text{Stability}_k(t)
=
100 - \sum_{i=1}^{5} w_i \, \phi_{i,k}(t),
\end{equation}
\endgroup
where $w_i$ are weighting coefficients that reflect the relative importance of each penalty term, with $\sum_{i=1}^{5}w_i=100$. 

\begin{figure}[t]
    \centering
    \includegraphics[width=\linewidth]{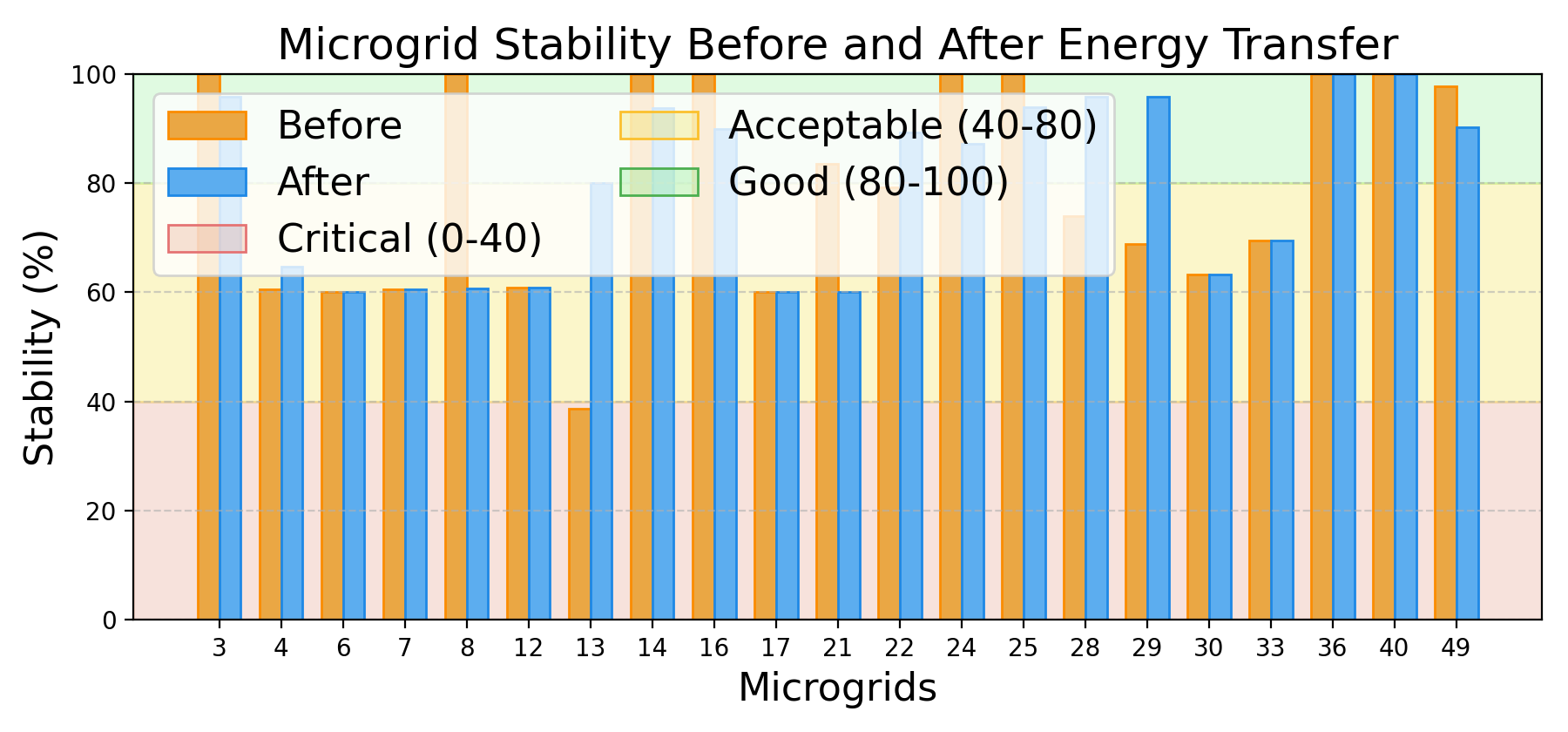}
    \caption{Stability Index for All MGs}
    \label{fig:stability_color_all}
\end{figure}

Fig.~\ref{fig:stability_color_all} compares the stability index before and after P2P trading for a representative 15-minute interval. The colored areas in the figure indicate three stability levels: critical ($0-40\%$), acceptable ($40-80\%$), and good ($80-100\%$). 
The effect of trading varies among microgrids because their generation, demand, battery SoC, and available trading opportunities differ. Some microgrids show a clear improvement after energy exchange. For example, $MG_{13}$ increases from approximately $39\%$ to $80\%$, while $MG_{29}$ increases from approximately $70\%$ to $95\%$. Other microgrids remain close to their initial stability level, indicating that no substantial correction is required during that interval. In some cases, the post-trading stability decreases because energy is transferred to support other microgrids, illustrating that the trading process does not necessarily improve the individual stability score of every participant at each time step. Despite these local variations observed in the representative 15-minute interval, the average stability index computed over the full 24-hour simulation horizon is $90.083\%$, indicating that the system maintains a high overall stability level over time.

\begin{figure}[ht]
    \centering
    \includegraphics[width=\linewidth]{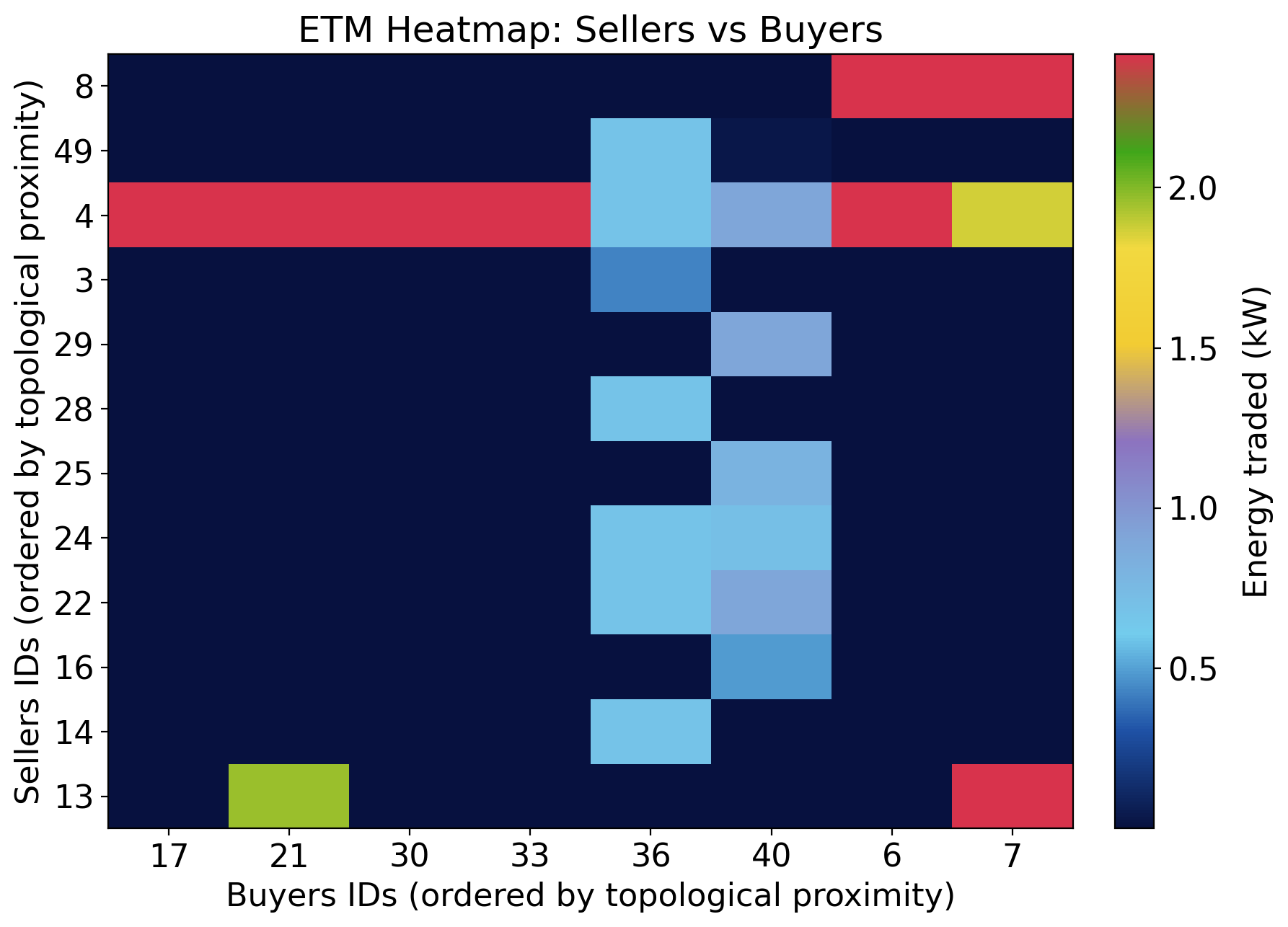}
    \caption{Heatmap of the ETM}
    \label{fig:heatmap}
\end{figure}

To examine the structure of P2P exchanges during a representative 15-minute trading interval, the Energy Transfer Matrix (ETM) was analyzed. Fig.~\ref{fig:heatmap} shows the bilateral transactions activated during this interval, where rows correspond to seller microgrids and columns correspond to buyer microgrid. Each non-zero element \(ETM_{ij}\) represents an active transfer from seller \(i\) to buyer \(j\), while the color scale indicates the corresponding transferred amount.

The heatmap shows a sparse trading pattern, with only a subset of seller-buyer pairs active during the considered interval. This sparsity reflects the fact that only some microgrids simultaneously have sufficient surplus or deficit to participate in P2P trading, while battery SoC, transfer limits, and network constraints further restrict the feasible exchanges. The transferred amounts also vary across active pairs. For example, seller \(MG_4\) is involved in several bilateral exchanges, whereas other sellers participate in only one or a few transactions.

While the ETM heatmap identifies the active bilateral exchanges and their corresponding transfer levels, it does not directly quantify the topological distance between trading partners. For this reason, the spatial distribution of the transactions is further evaluated using the \(LocalShare(\tau)\) indicator, defined as the percentage of the total traded energy exchanged between microgrids separated by at most \(\tau\) topological links:
\begingroup
\begin{equation}
LocalShare(\tau) = 
\frac{\sum_{i \neq j, D_{ij} \leq \tau} ETM_{ij}}{\sum_{i \neq j} ETM_{ij}} \times 100\%,
\end{equation}
\endgroup
where \(D_{ij}\) denotes the minimum topological distance between microgrids \(i\) and \(j\), expressed as the number of network links along the shortest path.

\begin{figure}[ht]
    \centering
    \includegraphics[width=\linewidth]{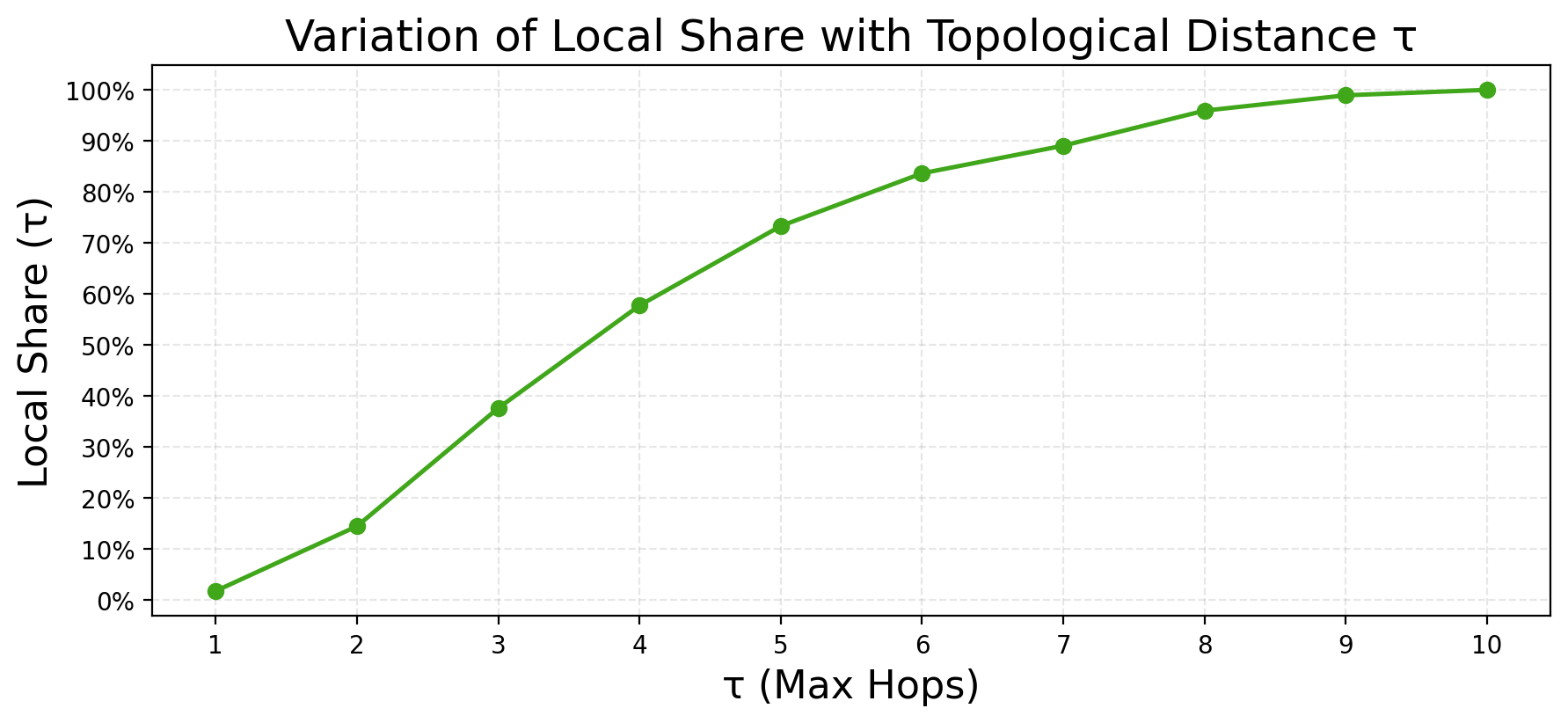}
    \caption{Proportion of Local Transactions Across Increasing Topological Distance $\tau$}
    \label{fig:LocalShare}
\end{figure}

Fig.~\ref{fig:LocalShare} presents the \(LocalShare(\tau)\) indicator, which represents the cumulative percentage of traded energy exchanged between microgrids separated by at most \(\tau\) topological links. Only about 1.7\% of the traded energy is exchanged between directly connected microgrids (\(\tau=1\)), indicating that the P2P mechanism is not limited to immediate neighbors. The cumulative share exceeds 57\% for a maximum topological distance of four links and 95\% for a distance of eight links. These results show that trading occurs across different network distances, while most of the exchanged energy remains concentrated within short and moderate topological ranges.

The economic performance of the P2P trading mechanism is evaluated using seller profit, buyer savings, and total welfare for the analyzed 15-minute  trading interval. In addition, a fairness analysis based on the Gini coefficient and Lorenz curve is included as a complementary assessment of the resulting benefit distribution.

For each seller microgrid \(i\), the profit is calculated as the revenue obtained from P2P energy sales after deducting the corresponding transaction fees:
\begingroup
\begin{equation}
\pi_i = \sum_{j \in \mathcal{B}} \left( price_{P2P} \, ETM_{ij} - T_{\text{fee},ij} \right).
\end{equation}
\endgroup

\begin{figure}[t]
    \centering
    \includegraphics[width=\linewidth]{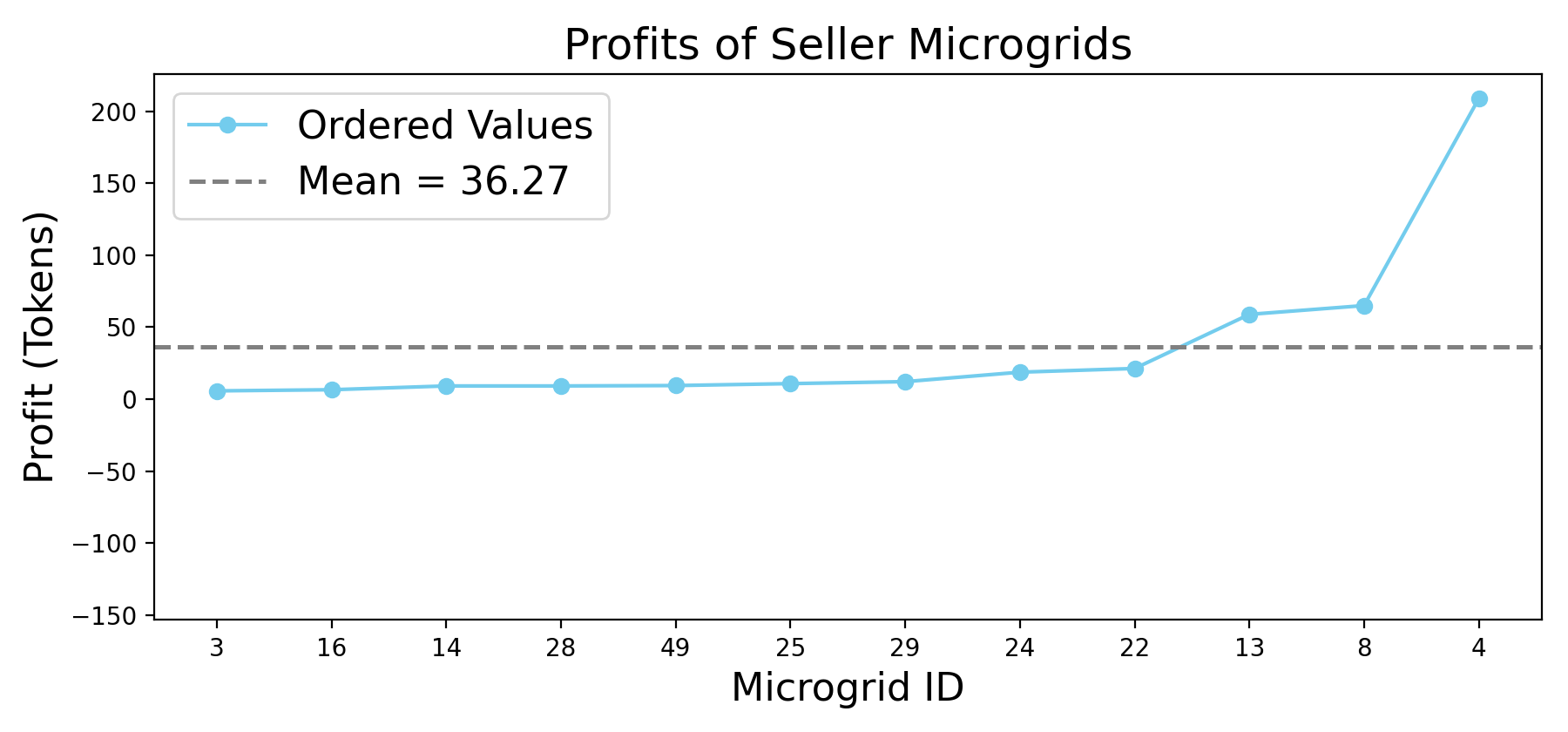}
    \caption{Distribution of Profits of Seller Microgrids}
    \label{fig:profit}
\end{figure}

Fig.~\ref{fig:profit} shows the ordered distribution of seller profits. All participating sellers obtain positive profits, with an average value of $36.27$ tokens. Most sellers obtain relatively low profits, while $MG_{13}$ and $MG_8$ achieve higher values and $MG_4$ obtains the highest profit, exceeding $200$ tokens. These differences are mainly related to the amount of energy sold by each microgrid  during the considered interval. Thus, sellers with larger feasible energy exchanges obtain higher economic returns, whereas sellers with limited trading activity receive lower profits.

\begin{figure}[!t]
    \centering
    \includegraphics[width=\linewidth]{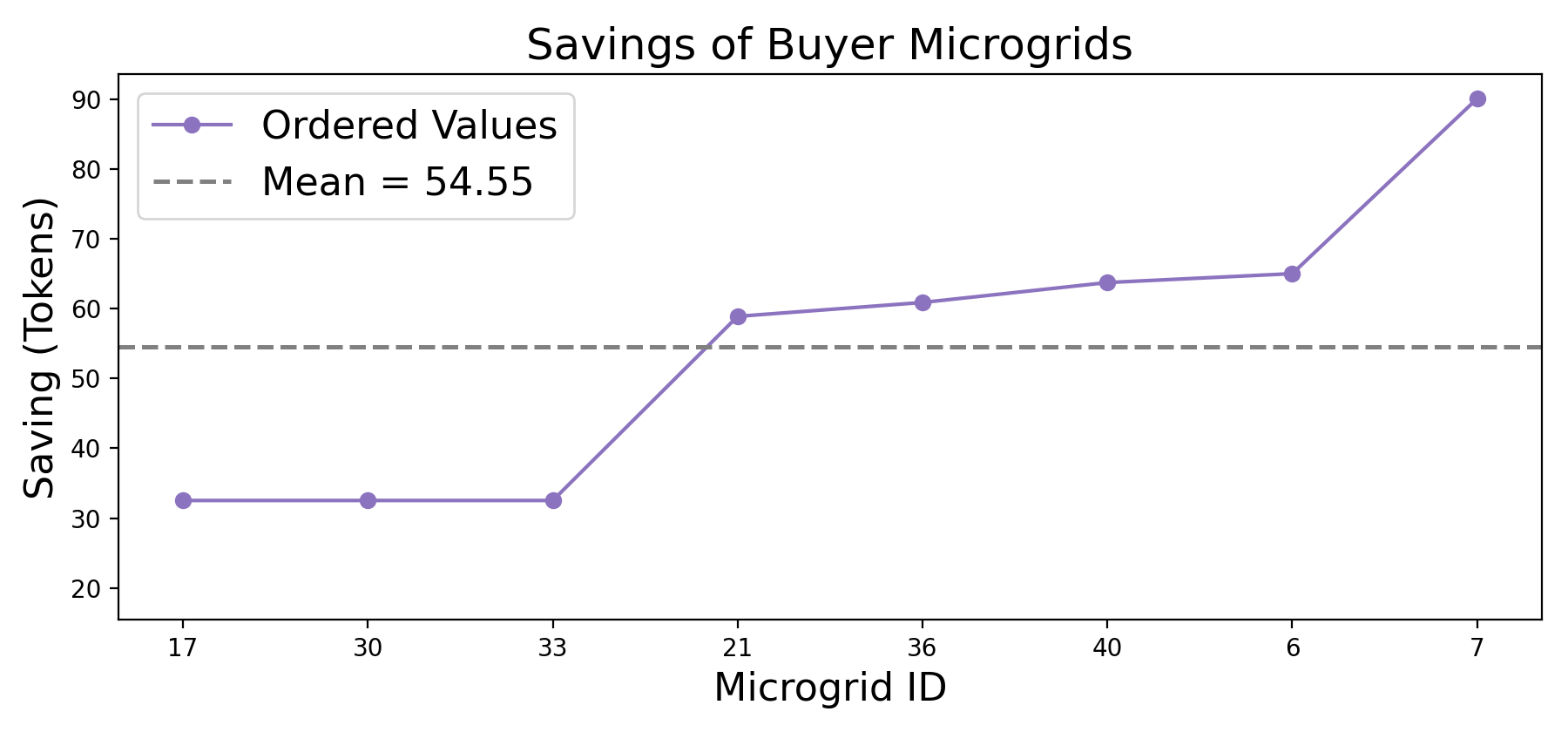}
    \caption{Distribution of Savings of Buyer Microgrids}
    \label{fig:saving}
\end{figure}

For buyer microgrids, the economic benefit is measured through the savings obtained by purchasing energy through the P2P market instead of importing the same amount from the main grid:
\begingroup
\begin{equation}
\text{Savings}_j = \sum_{i \in \mathcal{S}} \left[ price_{\text{grid}} - (1 + \kappa_{\text{fee}}) \, price_{P2P} \right] \, ETM_{ij}.
\end{equation}
\endgroup

As shown in Fig.~\ref{fig:saving}, all participating buyers obtain positive savings, with an average value of $54.55$ tokens. The savings range from approximately $32$ tokens for $MG_{17}$, $MG_{30}$, and $MG_{33}$ to about $90$ tokens for $MG_7$. These differences are mainly related to the amount of energy purchased through the P2P market during the considered interval. Buyers receiving larger feasible P2P energy transfers obtain higher savings because a larger amount of their demand is supplied at the P2P price rather than at the grid purchase price.

\begin{figure}
    \centering
    \includegraphics[width=\linewidth]{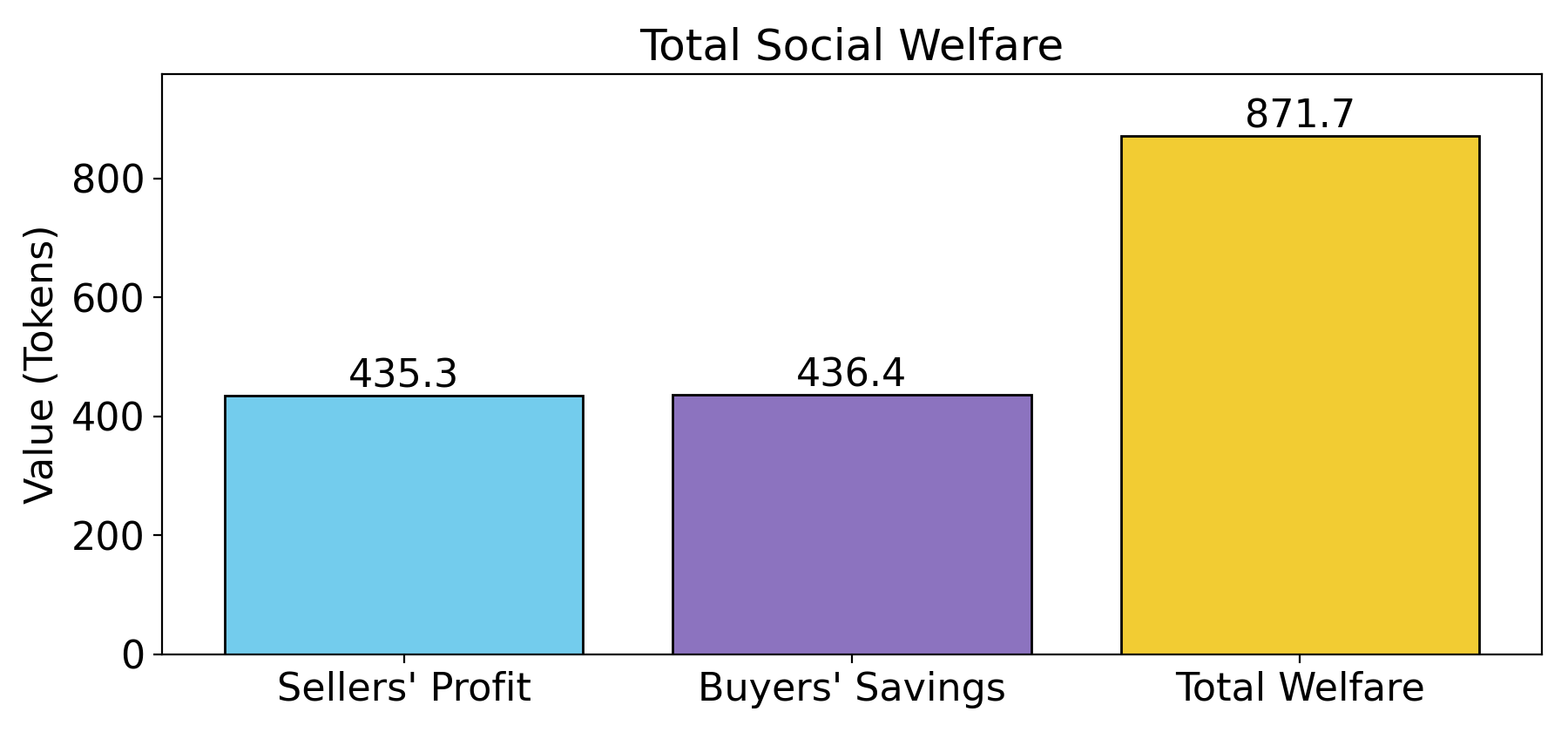}
    \caption{Total Social Welfare of the Microgrids Network}
    \label{fig:welfare}
\end{figure}

The aggregate economic performance is evaluated through total welfare, defined as the sum of seller profits and buyer savings. As shown in Fig.~\ref{fig:welfare}, total seller profit reaches $435.3$ tokens, while total buyer savings amount to $436.4$ tokens, resulting in a total welfare of $871.7$ tokens. The similar aggregate contributions of sellers and buyers indicate that both sides of the P2P market obtain economic benefits from the trading process.

To further evaluate how the economic benefits are distributed among individual participants, the Gini coefficient is computed using the combined distribution of seller profits and buyer savings:
\begingroup
\begin{equation}
G = \frac{1}{2 N^2 \bar{B}} \sum_{i=1}^{N} \sum_{j=1}^{N} \left| B_i - B_j \right|,
\end{equation}
\begin{equation}
B_n =
\begin{cases}
\pi_n, & \text{if } n \in \mathcal{S}, \\
\mathrm{Savings}_n, & \text{if } n \in \mathcal{B},
\end{cases}
\end{equation}
\endgroup
where \(N\) is the total number of participating microgrids, \(B_n\) denotes the economic benefit (i.e., profit or savings) of participant \(n\), and \(\bar{B}\) is the average benefit.

\begin{figure}[t]
    \centering
    \includegraphics[width=\linewidth]{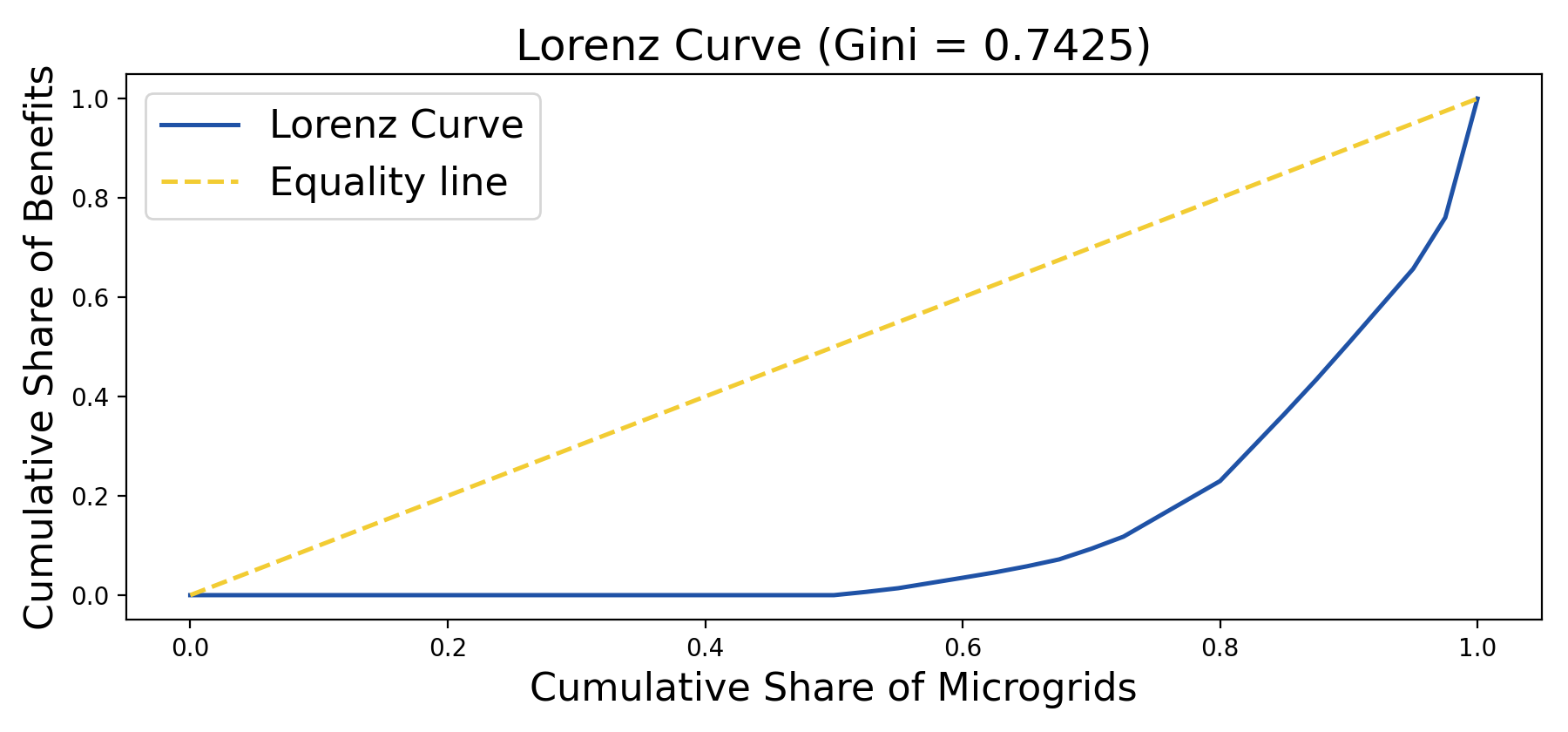}
    \caption{Lorenz Curve of Microgrid Profits}
    \label{fig:lorenz}
\end{figure}

The obtained value, \(G=0.7425\), indicates a relatively high inequality in the distribution of absolute economic benefits among the participating microgrids. This is also reflected by the Lorenz curve in Fig.~\ref{fig:lorenz}, which shows a pronounced deviation from the equality line. However, seller profits and buyer savings depend strongly on the amount of energy exchanged. Therefore, the Gini coefficient mainly characterizes the distribution of total economic benefits and does not directly indicate whether participants obtain similar benefits for comparable traded energy volumes.

To account for differences in trading volumes, the economic benefit is normalized by the amount of energy traded by each participant. For sellers and buyers, the normalized benefits are defined separately as:
\begin{equation}
x_i^{\mathcal{S}}=\frac{\pi_i}{E_i^{\mathrm{sold}}},\quad i\in\mathcal{S},
\qquad
x_j^{\mathcal{B}}=\frac{\mathrm{Savings}_j}{E_j^{\mathrm{bought}}},\quad j\in\mathcal{B}.
\end{equation}
where \(E_i^{\mathrm{sold}}\) is the total energy sold by seller \(i\), while \(E_j^{\mathrm{bought}}\) is the total energy purchased by buyer \(j\). These quantities are obtained directly from the Energy Transfer Matrix (ETM) as:
\begin{equation}
E_i^{\mathrm{sold}}=\sum_{j\in\mathcal{B}}ETM_{ij},\quad i\in\mathcal{S},
\qquad
E_j^{\mathrm{bought}}=\sum_{i\in\mathcal{S}}ETM_{ij},\quad j\in\mathcal{B}.
\end{equation}

The normalized benefits are then evaluated using the worst-off-to-mean ratio:
\begin{equation}
F_{\mathrm{worst}}
=
\frac{x_{\min}}{\bar{x}},
\end{equation}
where \(x_{\min}\) is the minimum normalized economic benefit among all participating microgrids and \(\bar{x}\) is the corresponding average normalized benefit. Values closer to one indicate that the least benefited participant receives an economic benefit per unit of traded energy close to the average value.

For the analyzed interval, we obtained \(F_{\mathrm{worst}}=0.9918 \). This result indicates that, after accounting for the amount of energy traded, the economic benefit per unit of energy is highly similar among participating microgrids. Therefore, the relatively high Gini coefficient is mainly associated with differences in absolute trading volumes and total economic benefits, rather than large differences in the economic benefit obtained per unit of traded energy.

\subsection{Evaluation of the PSO-DE Optimization Algorithm}
\label{sec:discussion}

The hyperparameters of the hybrid PSO--DE algorithm were automatically tuned offline using Optuna~\citep{Akiba2019} with the Tree-structured Parzen Estimator (TPE). During this stage, each candidate configuration was evaluated over several time steps selected from different periods of the day and using different random seeds (13, 21, 42, 189, 257, and 1001). For each configuration, the fitness values obtained across these time steps were averaged. This procedure was adopted to select a configuration that performs consistently under different operating conditions, rather than one that achieves a very low fitness only for a single time step. Early stopping was applied when no further improvement was observed, following the Optuna pruning strategy~\citep{Optuna2020}.

The configurations were ranked using a weighted composite score that combines three normalized performance indicators:
\begingroup
\begin{equation}
\text{WeightedScore} = \sum_{i=1}^{3} w_i \times m_i,
\end{equation}
\endgroup
where \(m_i\) is the normalized evaluation metrics and \(w_i\) their corresponding weights. The considered metrics are average fitness, best fitness, and convergence efficiency, defined by the number of iterations required to reach convergence. All metrics are normalized to the \([0,1]\) range before aggregation.

\begin{figure}[ht]
    \centering
    \includegraphics[width=\linewidth]{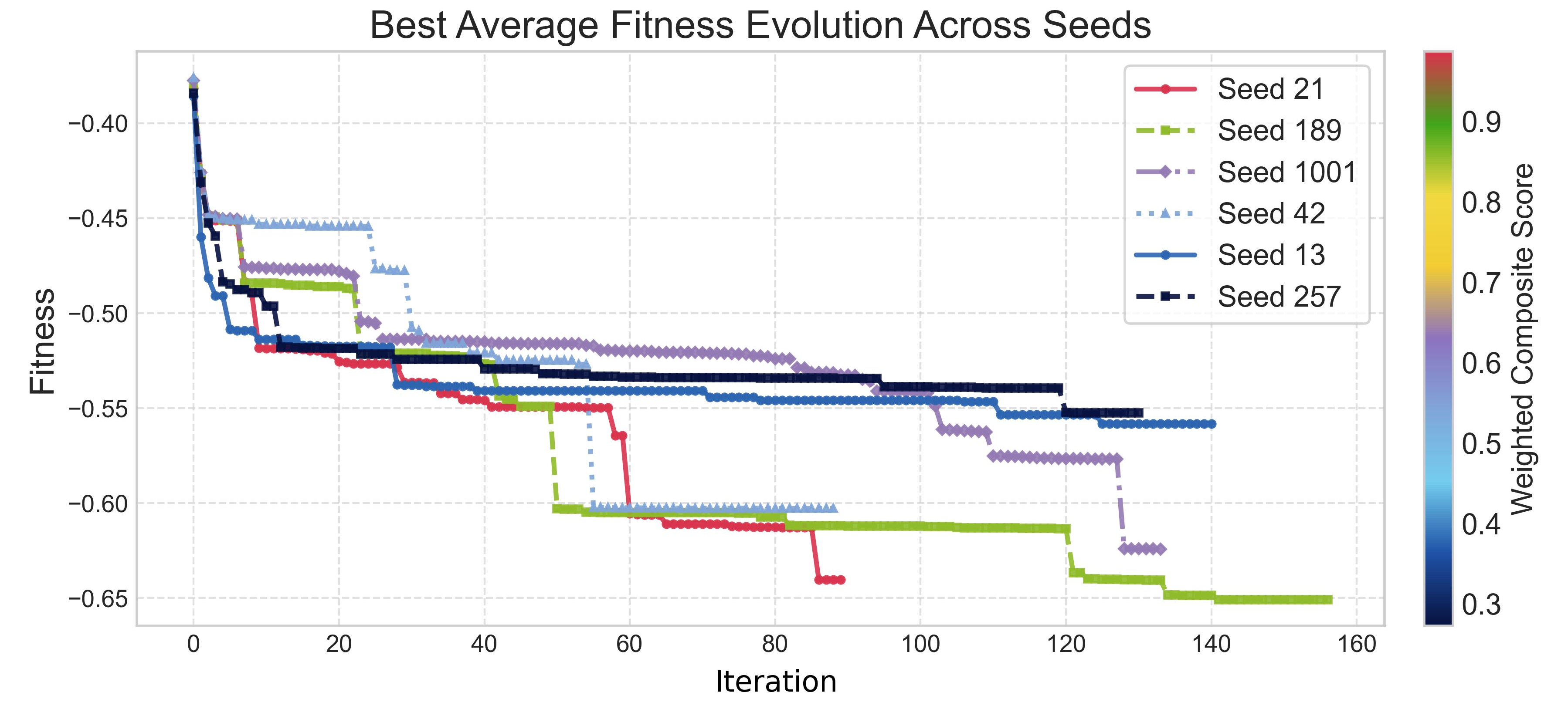}
    \caption{Comparison of Best Average Fitness Across All Seeds}
    \label{fig:fitness_evolution_all_seeds}
\end{figure}

Table~\ref{tab:optuna_hyper_table} reports the hyperparameter configuration selected for Seed~21, while Fig.~\ref{fig:fitness_evolution_all_seeds} compares the evolution of the average fitness obtained for the tested seeds. Seed~21 reaches an average fitness of approximately \(-0.6402\) within 90 iterations. Although Seed~189 achieves a slightly lower final average fitness, it requires substantially more iterations. Based on the weighted composite score, Seed~21 was therefore selected as the best overall configuration.

\begin{table}[ht]
\caption{Best Hyperparameters Found by Optuna for Seed 21 (Best Average Value)}
\label{tab:optuna_hyper_table}
\centering
\small
\begin{tabular}{|l|l|l|l|l|l|}
\hline
\textbf{Param} & \textbf{Value} & \textbf{Param} & \textbf{Value} & \textbf{Param} & \textbf{Value} \\
\hline
seed & 21 & \(\beta_{\text{de}}\) & 0.1762 & \(w_{\text{over}}\) & 0.6083 \\ \hline
\(Iter_{max}\) & 90 & $c1$ & 2.3263 & \(w_{\text{battery}}\) & 0.4911 \\ \hline
\(|P|\) & 525 & $c2$ & 2.0215 & \(w_{\text{outside}}\) & 0.6520 \\ \hline
$F$ & 0.7707 & \(w_{\text{net}}\) & 0.3912 & \(\theta_{\text{transf}}\) & 0.2231 \\ \hline
$CR$ & 0.4165 & \(w_{\text{risk}}\) & 0.1165 & \(\theta_{\text{mirror}}\) & 0.2131 \\ \hline
$w$ & 0.8125 & \(w_{\text{grid}}\) & 0.7177 & \(\text{th}_{\text{stagnation}}\) & 5 \\ \hline
\(\alpha_{\text{social}}\) & 0.5215 & \(w_{\text{score}}\) & 0.4019 & \(\text{best}_{\text{avg}}\) & -0.6402 \\ \hline
\end{tabular}
\end{table}

\begin{figure}[!t]
    \centering
    \includegraphics[width=\linewidth]{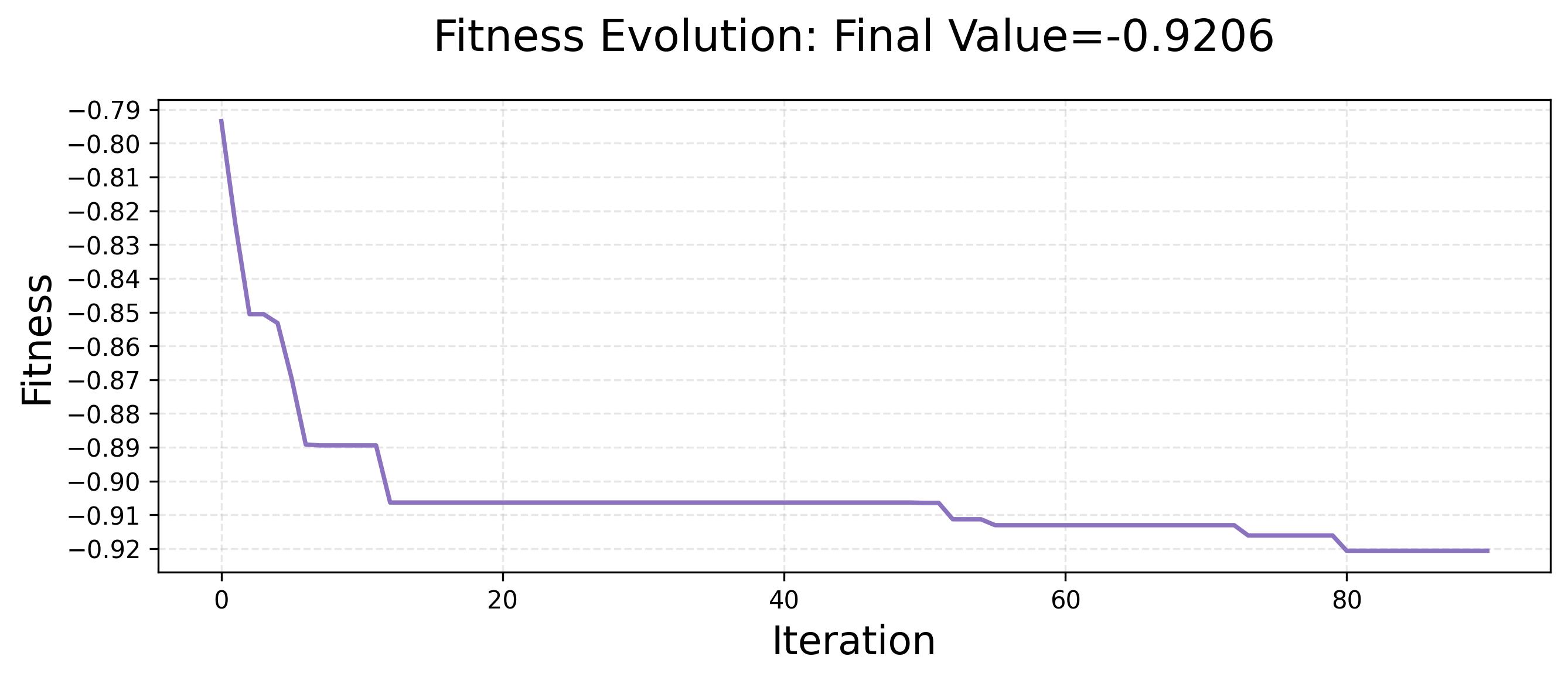}
    \caption{Best Fitness Values Considering Dynamicity}
    \label{fig:fitness_evolution_good_and_dynamic_periods}
\end{figure}

After the offline hyperparameter tuning stage, the selected configuration was used during the simulation. 
Fig.~\ref{fig:fitness_evolution_good_and_dynamic_periods} shows the evolution of the best fitness value over the iterations for a representative simulation time step. The fitness decreases rapidly during the first iterations, followed by longer intervals in which the best solution remains unchanged. Further improvements are obtained later in the search, and the fitness gradually stabilizes at a final value of \(-0.9206\). Since the fitness function is formulated as a minimization objective, the decreasing trend indicates progressive improvement of the solution during the optimization process.

To better understand the optimization dynamics of PSO-DE, an analysis of the evolution of exploration and exploitation over time is performed. These are derived from normalized diversity metrics, following the approach described in~\citep{eiben2015introduction}, and quantified using Eqs.~\eqref{eq:explor}-\eqref{eq:exploi}:
\begingroup
\begin{align}
\label{eq:explor}
\text{Exploration\%}(t) = \frac{\bar{d_t} - d_{\min}}{d_{\max} - d_{\min}} \times 100, \\
\label{eq:exploi}
\text{Exploitation\%}(t) = 100 - \text{Exploration\%}(t),
\end{align} \endgroup
where $\bar{d_t}$, $d_{min}$ and $d_{max}$ represent the average, minimum, and maximum pairwise distances between particles in the population, respectively.

\begin{figure}[!t]
    \centering
    \includegraphics[width=\linewidth]{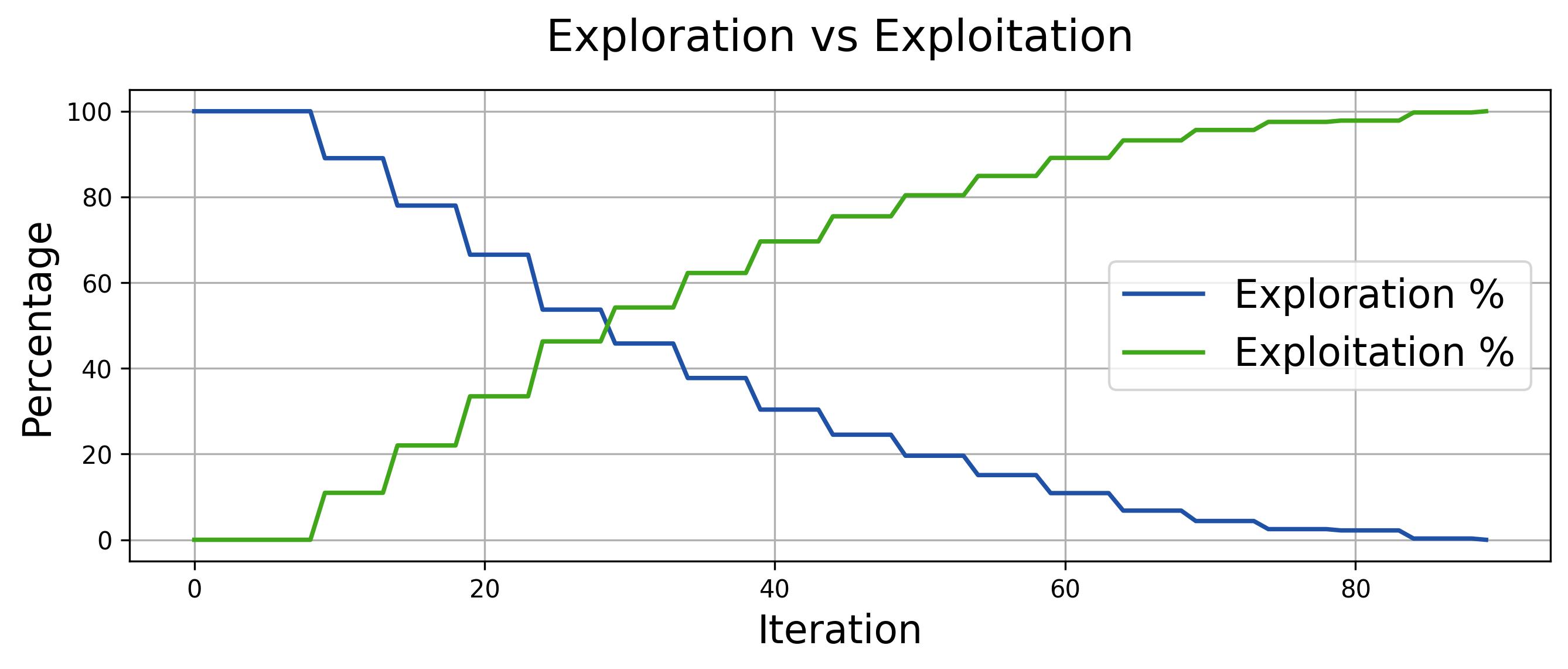}
    \caption{Exploration vs. Exploitation Dynamics for Best Period}
    \label{fig:exploration_vs_exploitation_best_period_perc}
\end{figure}

As shown in Fig.~\ref{fig:exploration_vs_exploitation_best_period_perc}, the dynamics follow the expected exploration–exploitation pattern: the algorithm begins with high exploration that gradually shifts toward exploitation. Fluctuations appear as the swarm briefly concentrates around local optima, causing exploitation spikes, followed by renewed exploration when better solutions arise. As shown together with the fitness evolution in
Fig.~\ref{fig:fitness_evolution_good_and_dynamic_periods}, this transition is accompanied by successive improvements in the best fitness, even after temporary plateaus. This indicates that the hybrid PSO-DE algorithm can progressively refine the solutions while preserving sufficient search diversity to continue improving the objective value.

\begin{figure}[!t]
    \centering
    \includegraphics[width=\linewidth]{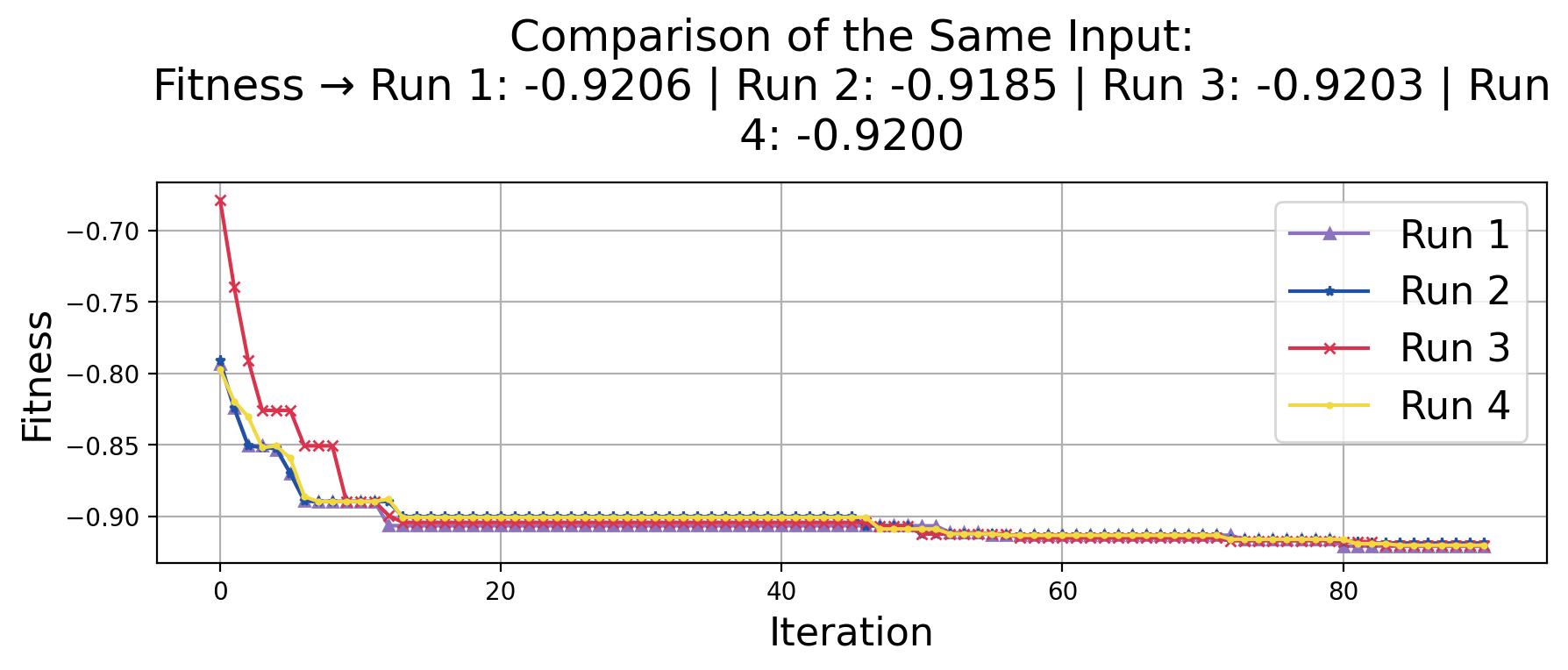}
    \caption{Fitness evolution over four independent PSO--DE runs under identical operating conditions.}
    \label{fig:comparison_best_fitness}
\end{figure}

To assess the method's stability, independent runs were performed for the same simulation time step and under identical operating conditions. Fig.~\ref{fig:comparison_best_fitness} compares the evolution of the best fitness value across the considered runs.
All runs have very similar convergence behavior and final fitness values. The maximum difference between the final fitness values is only \(0.0021\), indicating that the algorithm produces consistent solution quality across repeated runs under the same operating conditions.

To further compare the convergence behavior across runs, Dynamic Time Warping (DTW) is used to measure the similarity between the fitness trajectories. DTW allows two convergence curves to be compared even when improvements occur at slightly different iterations. Lower DTW values indicate more similar convergence trajectories.

\begin{table}[!t]
\caption{DTW distances between the fitness trajectories of independent PSO--DE runs}
\label{tab:stability_pso}
\centering
\small
\begin{tabular}{|l|c|l|c|}
\hline
\textbf{Run Pair} & \textbf{DTW Distance} &
\textbf{Run Pair} & \textbf{DTW Distance}\\ \hline
Run 1 vs Run 2 & 0.0371 & Run 2 vs Run 3 & 0.1264\\ \hline
Run 1 vs Run 3 & 0.1296 & Run 2 vs Run 4 & 0.0166\\ \hline
Run 1 vs Run 4 & 0.0376 & Run 3 vs Run 4 & 0.1343\\ \hline
\end{tabular}
\end{table}

The DTW results reported in Table~\ref{tab:stability_pso} show that the convergence trajectories are generally similar across repeated runs. The smallest distance is obtained between Runs 2 and 4, while the largest distances involve Run3. Together with the very small variation in the final fitness values, these results indicate good repeatability of the PSO-DE optimization under the considered operating condition.

\section{Conclusion and Future Work}
\label{sec:conclusion}

In this paper, we have presented a two-level coordination framework for P2P energy trading among interconnected microgrids. The proposed approach uses local generation, demand, and battery state to determine whether each microgrid acts as a seller or buyer. A hybrid PSO-DE algorithm then selects feasible seller-buyer pairs and determines the corresponding bilateral energy exchanges while respecting storage and network constraints. These optimized exchanges are represented through the Energy Transfer Matrix (ETM), which is subsequently passed through the Blockchain-Based Coordination Layer (BCL) to smart contracts for transaction verification, settlement, and immutable record keeping.

Simulation results obtained for a network of 50 interconnected microgrids showed a $45\%$ reduction in energy imported from the main grid and an average stability level of $90.083\%$, confirming the effectiveness of the proposed framework under time varying operating conditions. Overall, the results indicate that combining constraint-aware P2P optimization with decentralized transaction execution can improve local energy utilization while reducing dependence on the main grid.

Future work will investigate more advanced forecasting methods, adaptive pricing strategies, decentralized storage coordination, and larger scale real time implementations to further assess the effectiveness and scalability of the proposed framework.

\section*{Acknowledgments}
This work was supported by a grant of the Ministry of Research, Innovation and Digitization, CNCS/CCCDI-UEFISCDI, project number PN-IV-P8-8.1-PRE-HE-ORG-2024-0194, within PNCDI IV.

\bibliographystyle{elsarticle-harv}
\bibliography{cite}

\end{document}